\documentclass[pdflatex,sn-mathphys-num]{kn-arxiv}
\usepackage{amsmath,amssymb,amsthm,mathtools,mathrsfs}
\usepackage{enumitem}
\usepackage{microtype}
\theoremstyle{thmstyleone}
\newtheorem{theorem}{Theorem}[section]
\newtheorem{proposition}[theorem]{Proposition}
\newtheorem{lemma}[theorem]{Lemma}
\newtheorem{corollary}[theorem]{Corollary}
\theoremstyle{thmstylethree}
\newtheorem{definition}[theorem]{Definition}
\theoremstyle{thmstyletwo}

\newcommand{\dd}{\mathrm d}
\newcommand{\ii}{\mathrm i}
\newcommand{\Ric}{\operatorname{Ric}}
\newcommand{\Lie}{\mathcal L}
\newcommand{\Dom}{\operatorname{Dom}}
\newcommand{\HH}{\mathcal H}
\DeclareMathOperator{\Impart}{Im}
\DeclareMathOperator{\Repart}{Re}
\begin{document}

\title[Growing-mode rigidity for Kerr--Newman]{Growing-mode rigidity for\\coupled Kerr--Newman perturbations}
\author*{\fnm{Rong-Zhen} \sur{Guo}\textsuperscript{*}}
\email{grzgrqc@gmail.com}
\author{\fnm{Bao-Zong} \sur{Wang}}
\author{\fnm{Kai} \sur{Liu}}

\abstract{%
We prove growing-mode rigidity for the coupled linearized Einstein--Maxwell
equations on rotating, charged, subextremal Kerr--Newman exteriors. A
mode with $\Impart\omega>0$, smooth at the future horizon and
the axes, and exponentially decaying at infinity through two Cartesian
spatial derivatives, is generated by a single smooth infinitesimal
diffeomorphism of the metric and Maxwell field. We apply a matrix reduction
and a Fourier--Laplace transform to the first-order radiative equations,
retain the angular dependence, and derive a quadratic frequency identity.
Two zero-frequency angular
inequalities and strict subextremality make its energy forms positive and
exclude growing radiative fields. The tensor boundary conditions supply the
required supported extensions and endpoint estimates, including the
exceptional horizon exponent. A normalized Maxwell two-form then yields a
linearized conformal Killing--Yano structure whose divergence recovers the
common gauge vector. The result covers every azimuthal number without a
smallness assumption on rotation or charge. It applies, in particular,
to outgoing tensor modes with smooth conformally rescaled amplitudes at
future null infinity.
}
\maketitle
\hypersetup{pdftitle={Growing-mode rigidity for coupled Kerr--Newman perturbations},
  pdfauthor={Rong-Zhen Guo, Bao-Zong Wang, Kai Liu}}

\section{Introduction}\label{sec:introduction}

The stability of the Kerr--Newman black hole \cite{NewmanEtAl} involves the
coupled response of its geometry and electromagnetic field. A perturbation of the Maxwell field
changes the stress tensor and therefore the metric; the metric perturbation
in turn enters the Maxwell equations. For Kerr--Newman, the resulting coupling
between the gravitational and electromagnetic radiative degrees of freedom
is a central difficulty in the stability problem. At the level of modes, the
question is whether the linearized Einstein--Maxwell equations admit a
nontrivial solution with time dependence $e^{-\ii\omega t}$ and
$\Impart\omega>0$, regular at the future horizon and decaying at spatial
infinity. Since an infinitesimal diffeomorphism has the form
$(\Lie_Xg,\Lie_XF)$, nontriviality is understood modulo a common gauge
transformation of the two fields.

For the nonrotating charged family, Moncrief developed a gauge-invariant
Hamiltonian reduction \cite{MoncriefRN}, and Giorgi proved linear stability
throughout the subextremal Reissner--Nordstr\"om range \cite{GiorgiRN}.
For Kerr--Newman, the classical Newman--Penrose systems are presented by
Chandrasekhar \cite{Chandrasekhar}. In a tensorial formulation, Giorgi
derived a coupled Teukolsky system and a generalized Regge--Wheeler system
\cite{GiorgiEquations}, and developed a physical-space approach based on
the Carter tensor and commutation operators \cite{GiorgiCarter}.
The first-order Newman--Penrose systems are the starting point of the
present argument.

Pani, Berti and Gualtieri analyzed the coupled perturbations and their
quasinormal modes to first order in rotation \cite{PaniBertiGualtieri}.
Numerical work of Dias, Godazgar and Santos provides strong evidence for mode
stability over a broad range of Kerr--Newman parameters
\cite{DiasGodazgarSantos,DiasGodazgarSantos2022}. For weakly charged,
slowly rotating Kerr--Newman black holes, He proved linear stability
\cite{He}, extending the resolvent approach developed for slowly rotating
Kerr by H\"afner, Hintz and Vasy \cite{HaefnerHintzVasy}.
Giorgi established boundedness and decay for the coupled Teukolsky system
at small rotation and charge \cite{GiorgiDecay}.
Giorgi and Wan treated slow rotation and general subextremal charge in
axial symmetry \cite{GiorgiWan}. For axisymmetric coupled perturbations, Moncrief and
Gudapati construct a positive conserved energy throughout the subextremal
range \cite{MoncriefGudapati}. The present mode problem allows arbitrary
rotation and charge in the strictly subextremal range and imposes no axial
symmetry on the perturbation.

For Kerr, the Newman--Penrose formalism \cite{NewmanPenrose} leads to
Teukolsky's decoupled radiative equations \cite{Teukolsky}. Whiting's
transform excludes growing modes \cite{Whiting}, and its extension to real
frequencies was proved for the scalar wave equation by Shlapentokh-Rothman
\cite{ShlapentokhRothman} and for the Teukolsky equation by Andersson, Ma,
Paganini and Whiting \cite{AnderssonMaPaganiniWhiting}. Teixeira da Costa
treated the extremal Teukolsky problem and obtained quantitative bounds
\cite{TeixeiraDaCosta}. Casals and Teixeira da Costa related mode stability
to hidden spectral symmetries for Kerr and Kerr--de Sitter \cite{CasalsTeixeira}.
For the scalar wave equation on subextremal Kerr--Newman, Civin proved
mode stability and a quantitative real-frequency estimate
\cite{Civin}.

For the coupled Kerr--Newman equations, Hintz identifies
an explicit matrix integrating factor for the first-order radiative systems
and proves real-axis mode stability for the radiative systems by angular
separation \cite{HintzSeparation}. The same reduction at complex frequency is
used in the quasinormal-mode calculations of Destounis, Cardoso and Hintz
\cite{DestounisCardosoHintz}. We start from these equations and their
Fourier transform to give a direct exclusion argument in the upper
half-plane. The angular operator is kept on a Hilbert space, and its
zero-frequency spectral inequalities provide the sign of the transformed
energy. The supported extensions used in this argument follow the
distributional approach to the Whiting transform developed by Petersen
and Vasy \cite{PetersenVasy}.

The matrix separation has also been extended to Kerr--Newman--de Sitter
by Yoshida \cite{Yoshida}
and to Kerr--Newman--(anti-)de Sitter by Zhao
\cite{Zhao}.
For positive cosmological constant, Hintz proved nonlinear stability
for slowly rotating charged black holes \cite{HintzKNdS}.
Here we use the asymptotically flat radiative systems to prove rigidity
for the full tensor equations.

We establish growing-mode rigidity for the full coupled tensor equations on
every background with $M>0$, $a>0$, $Q>0$ and $a^2+Q^2<M^2$. The admissible
fields extend smoothly through the future horizon at each finite advanced
time, are smooth at the axes, and satisfy exponential bounds at infinity
through two spatial derivatives. For every such mode we construct one global
smooth modal vector field $X$ for which
\begin{equation}\label{eq:intro-gauge}
 h=\Lie_Xg,\qquad f=\Lie_XF.
\end{equation}
The precise tensor space and gauge group are given in
Section~\ref{sec:setting}.

Hintz also discusses a route from real-axis to upper-half-plane mode
stability by continuation in the black-hole parameters, using a stable
reference family and a priori frequency bounds
\cite{HintzSeparation}.
We prove the upper-half-plane estimate directly on each fixed background.
There are two main parts to the proof. The first excludes the radiative
fields. The tensor boundary conditions lead to radial amplitudes whose
supported Fourier--Laplace transforms satisfy an operator pencil quadratic
in $\omega$. The constant and quadratic coefficients give nonnegative
energy forms, and the quadratic form of the linear coefficient is real.
Multiplying the energy identity by $\bar\omega$ and taking imaginary parts
eliminates this linear contribution and forces the transformed fields to
vanish. At complex frequency the angular operator is generally
non-self-adjoint. For the spin-weighted spheroidal operators on Kerr,
Finster and Smoller obtained a spectral decomposition at complex aspherical
parameter with bounded imaginary part \cite{FinsterSmoller}.
Keeping the coupled operator on a fixed domain makes the zero-frequency
spectral inequalities available throughout the upper half-plane without
a complex-frequency eigenfunction expansion.

The second part identifies the nonradiating kernel. For Kerr, the role of
this kernel was established in Wald's analysis of perturbations with
vanishing extreme Weyl components \cite{Wald}. The local gauge invariants
of Aksteiner and B\"ackdahl and their characterization by a compatibility
complex \cite{AksteinerBackdahl,AksteinerEtAl} enter the Kerr tensor-mode
analysis of Andersson, H\"afner and Whiting \cite{AnderssonHaefnerWhiting}.
For Kerr--Newman, Hintz announces its
description, at real frequencies, as gauge and black-hole parameter
variations \cite{HintzSeparation}. At the nonzero complex
frequencies considered here we give an explicit common gauge vector.
The non-null background
Maxwell field determines a normalized complex two-form whose divergence,
divided by three, is the stationary Killing field. Radiative vanishing
preserves its conformal Killing--Yano equation to first order. Varying the
normalized divergence then recovers the metric gauge vector, and a
fixed-metric Maxwell argument shows that this same vector generates the
electromagnetic perturbation. The construction uses the electrovacuum
hidden-symmetry structure underlying Killing-spinor characterizations of
Kerr--Newman \cite{ColeValienteKroon}.

The transformed positive form provides the
mechanism despite the indefinite stationary energy in the ergoregion.
Section~\ref{sec:overview} gives the proof outline. Sections~\ref{sec:reduction}
and~\ref{sec:boundary} pass from tensors to the radial fields;
Sections~\ref{sec:angular}--\ref{sec:energy} exclude their growing modes,
and Section~\ref{sec:kernel} recovers the gauge vector.

\medskip
\noindent\textit{Note added.}
After completing this manuscript, we became aware of the recent arXiv
preprint by Xu, Sang and Dai \cite{XuSangDai}. Their Corollary~3.4
establishes closed-upper-half-plane mode stability under their geometric
boundary conditions, including a growing-mode rigidity result overlapping
with ours. Our growing-mode rigidity result and its proof were obtained
independently of that work.

\section{Geometric setting and main theorem}\label{sec:setting}

Fix $M>0$, $a>0$, $Q>0$ with $a^2+Q^2<M^2$, and set
\begin{equation}\label{eq:background-functions}
 r_\pm=M\pm\sqrt{M^2-a^2-Q^2},\qquad
 \Sigma=r^2+a^2\cos^2\theta,\qquad
 \Delta=(r-r_+)(r-r_-).
\end{equation}
The horizon angular velocity and surface gravity are
\begin{equation}\label{eq:horizon-constants}
 \Omega_H=\frac{a}{r_+^2+a^2},\qquad
 \kappa_H=\frac{r_+-r_-}{2(r_+^2+a^2)}.
\end{equation}
On the exterior $\mathcal M=\mathbb R_t\times(r_+,\infty)_r\times S^2$,
the Kerr--Newman metric and Maxwell field are
\begin{align}
 g={}&-\frac{\Delta}{\Sigma}(\dd t-a\sin^2\theta\,\dd\phi)^2
       +\frac{\Sigma}{\Delta}\dd r^2+\Sigma\,\dd\theta^2
       +\frac{\sin^2\theta}{\Sigma}
        \bigl((r^2+a^2)\dd\phi-a\dd t\bigr)^2,
        \label{eq:metric}\\
 F={}&\dd A_{\rm em},\qquad
 A_{\rm em}=-\frac{Qr}{\Sigma}(\dd t-a\sin^2\theta\,\dd\phi).
 \label{eq:maxwell-background}
\end{align}
We use signature $(-+++)$ and take $\phi$ to have period $2\pi$.
Write $T=\partial_t$ and $\Phi=\partial_\phi$.
Our curvature convention is
\[
 [\nabla_c,\nabla_d]V^a=R^a{}_{bcd}V^b,\qquad
 \Ric_{bd}=R^a{}_{bad}.
\]

Let
\begin{equation}\label{eq:einstein-maxwell}
 \mathcal E(g,F)=\left(
 \Ric(g)_{ab}-2\left(F_{ac}F_b{}^c-\tfrac14g_{ab}F_{cd}F^{cd}\right),
 \dd F,\ \dd(*_gF)\right).
\end{equation}
Its linearization is extended complex linearly. Fix
$m\in\mathbb Z$ and $\omega\in\mathbb C$ with
$\beta:=\Impart\omega>0$, and put $\mu=-\ii\omega$.

\begin{definition}[Admissible tensor modes]\label{def:admissible}
The space $\mathcal S_{a,Q,m,\omega}$ consists of smooth complex pairs
$(h,f)$, where $h$ is a symmetric two-tensor and $f$ a two-form, satisfying
\begin{equation}\label{eq:mode-equations}
 D\mathcal E_{(g,F)}(h,f)=0,\qquad
 \Lie_T(h,f)=\mu(h,f),\qquad
 \Lie_\Phi(h,f)=\ii m(h,f),
\end{equation}
with the following boundary conditions.
\begin{enumerate}[label=(\roman*),leftmargin=*]
\item In ingoing coordinates defined by
\begin{equation}\label{eq:ingoing}
 \dd v=\dd t+\frac{r^2+a^2}{\Delta}\dd r,\qquad
 \dd\widetilde\phi=\dd\phi+\frac a\Delta\dd r,
\end{equation}
the tensors extend smoothly through $r=r_+$ locally at every finite $v$.
At the axes, smoothness means smooth tensor components in the north and
south stereographic charts of the angular sphere, using
$\widetilde\phi$ near the horizon. Horizon regularity here is local
future-horizon regularity; extension to the bifurcation sphere is not required.
\item In asymptotic Cartesian coordinates
$(x,y,z)=r(\sin\theta\cos\phi,\sin\theta\sin\phi,\cos\theta)$, there are
$\eta>0$, $R>r_+$ and constants $C_\alpha$ such that, at $t=0$,
\begin{equation}\label{eq:tensor-decay}
 |\partial_{x,y,z}^\alpha h_{ab}|+
 |\partial_{x,y,z}^\alpha f_{ab}|
 \le C_\alpha e^{-\eta r},\qquad
 |\alpha|\le2,\quad r\ge R,
\end{equation}
uniformly in angle, for all spacetime Cartesian components. The constants
may depend on the mode and the background parameters.
\end{enumerate}
\end{definition}

The gauge space $\mathcal X_{a,Q,m,\omega}$ consists of global smooth complex
vector fields $X$ with
\begin{equation}\label{eq:vector-modes}
 [T,X]=\mu X,\qquad [\Phi,X]=\ii mX,
\end{equation}
smoothness at both axes, and the same local smooth future-horizon extension
property. These mode and regularity conditions define the gauge space. Set
\begin{equation}\label{eq:gauge-space}
 \mathcal KX=(\Lie_Xg,\Lie_XF),\qquad
 \mathcal G_{a,Q,m,\omega}
 =\mathcal S_{a,Q,m,\omega}\cap\mathcal K(\mathcal X_{a,Q,m,\omega}).
\end{equation}

\begin{theorem}[Growing-mode rigidity]\label{thm:main}
For every $M>0$, $a>0$, $Q>0$ with $a^2+Q^2<M^2$, every
$m\in\mathbb Z$, and every $\omega$ with $\Impart\omega>0$,
\begin{equation}\label{eq:main-quotient}
 \mathcal S_{a,Q,m,\omega}=\mathcal G_{a,Q,m,\omega}.
\end{equation}
More explicitly, for every $(h,f)\in\mathcal S_{a,Q,m,\omega}$ there is
$X\in\mathcal X_{a,Q,m,\omega}$ such that
$h=\Lie_Xg$ and $f=\Lie_XF$.
\end{theorem}

The theorem excludes exponentially growing perturbations modulo the common
action of infinitesimal diffeomorphisms on the metric and Maxwell field.
Both radiative polarizations and every azimuthal number are included.
The argument uses the exact coupled equations across the rotating charged
subextremal range.
The constructed gauge vector also decays exponentially through one
Cartesian derivative; see Lemma~\ref{lem:gauge-decay}.

\subsection{Outgoing tensor modes on hyperboloidal slices}
\label{sec:hyperboloidal-tensors}

Outgoing tensor modes can be described by regular amplitudes on spacelike
slices meeting the future horizon and future null infinity. We make this
description precise using the stationary height-function construction of
\cite{Zenginoglu}. Choose primitives
\[
 r_*'=\frac{r^2+a^2}{\Delta},\qquad \phi_*'=\frac a\Delta,
\]
and introduce
\begin{equation}\label{eq:hyperboloidal-coordinates}
 \tau=t-\mathfrak h(r),\qquad \phi^\sharp=\phi+p(r),\qquad
 R=r^{-1}.
\end{equation}
The real functions $\mathfrak h,p$ are chosen so that
\begin{equation}\label{eq:hyperboloidal-height}
 \begin{array}{c|cc}
 &r\text{ near }r_+&r\text{ sufficiently large}\\\hline
 \mathfrak h(r)&-r_*(r)+r&r_*(r)+\gamma/r+C_\infty\\
 p(r)&\phi_*(r)&0
 \end{array},\qquad \gamma>\frac{a^2}{2}.
\end{equation}
Thus $\tau=v-r$ and $\phi^\sharp=\widetilde\phi$ near the horizon, while
$\tau$ approaches retarded time at infinity. The slices can be made
spacelike throughout. Indeed,
\begin{equation}\label{eq:hyperboloidal-spacelike}
 g^{-1}(\dd\tau,\dd\tau)
 =\frac{\Delta(\mathfrak h')^2-(r^2+a^2)^2/\Delta
                                      +a^2\sin^2\theta}{\Sigma}.
\end{equation}
For $\mathfrak h'=1-r_*'$ the numerator is
$-r^2-2Mr+Q^2-a^2\cos^2\theta<0$. For
$\mathfrak h'=r_*'-\gamma/r^2$ it tends to
$a^2\sin^2\theta-2\gamma<0$ as $r\to\infty$. The admissible values
of $\mathfrak h'$ form an interval at each radius, so a cutoff between
these two derivatives at large radius gives the required slices.
In the coordinates $(\tau,R,\theta,\phi^\sharp)$, the conformal metric
$\bar g=R^2g$ extends smoothly and nondegenerately to $R=0$, which is
future null infinity. Substitution in \eqref{eq:metric} gives
\begin{equation}\label{eq:hyperboloidal-conformal-metric}
 \bar g=2\dd\tau\,\dd R
       +(2\gamma-a^2\sin^2\theta)\dd R^2
       +\dd\theta^2+\sin^2\theta\,(\dd\phi^\sharp)^2+O(R),
\end{equation}
where the remainder has smooth coefficients in the compactified coframe.
In particular,
\[
 \left.\bar g^{-1}(\dd R,\dd R)\right|_{R=0}=0,\qquad
 \left.\bar g^{-1}(\dd\tau,\dd\tau)\right|_{R=0}
                         =a^2\sin^2\theta-2\gamma<0.
\]

For a definite gauge-fixed formulation, take the linear de Donder
condition relative to the background:
\begin{equation}\label{eq:hyperboloidal-wave-gauge}
 \nabla^a\bigl(h_{ab}-\tfrac12 g_{ab}\operatorname{tr}_g h\bigr)=0.
\end{equation}
The Maxwell variable is the two-form $f$, on which electromagnetic
potential gauge transformations act trivially. Fix $R$ under the
linearization. The conformal weights are then $2$ for the metric
perturbation and $0$ for the Maxwell two-form:
\begin{equation}\label{eq:hyperboloidal-amplitudes}
 \bar h_\omega=e^{\ii\omega\tau}R^2h,\qquad
 \bar f_\omega=e^{\ii\omega\tau}f.
\end{equation}
The first weight expresses $\delta\bar g=R^2h$ at fixed $R$; the second
agrees with $*_{\bar g}=*_g$ on two-forms in four dimensions.
Both amplitudes are independent of $\tau$, since $T=\partial_\tau$.

The hyperboloidal outgoing boundary conditions are smoothness of the
physical modal tensors at $r=r_+$ in the coframe
$(\dd\tau,\dd r,\dd y^A)$, and smoothness of
$\bar h_\omega,\bar f_\omega$ at $R=0$ in
$(\dd\tau,\dd R,\dd y^A)$. Here $y^A$ are regular north or south
angular coordinates built from $\theta,\phi^\sharp$; the conditions
include joint radial and angular smoothness at both boundary spheres.

\begin{proposition}[Hyperboloidal tensor modes]\label{prop:hyperboloidal-inputs}
Let $(h,f)$ be a smooth modal solution of the full linearized
Einstein--Maxwell equations with $\Impart\omega=\beta>0$ and the
hyperboloidal outgoing boundary conditions above. Then
$(h,f)\in\mathcal S_{a,Q,m,\omega}$. In particular, this applies to
solutions in the de Donder gauge \eqref{eq:hyperboloidal-wave-gauge}.
The Cartesian bounds \eqref{eq:tensor-decay} hold for every
$0<\eta<\beta$. Consequently, Theorem~\ref{thm:main} supplies a common
smooth modal gauge vector generating $(h,f)$.
\end{proposition}

\begin{proof}
Near the horizon, $(\tau,r,\phi^\sharp)=(v-r,r,\widetilde\phi)$ is a
smooth change of ingoing coordinates. The horizon and axis conditions
therefore give the extension required by Definition~\ref{def:admissible}
at every finite advanced time.

At infinity $p=0$. On a regular angular chart the compactified coframe
is related to the spacetime Cartesian coframe by
\begin{equation}\label{eq:hyperboloidal-cartesian-coframe}
 \dd\tau=\dd t-\mathfrak h'(r)\dd r,\qquad
 \dd R=-r^{-2}\dd r,\qquad
 \dd r=\frac{x_i}{r}\dd x^i,\qquad
 \dd y^A=\frac1r\,b^A_i(x/r)\dd x^i,
\end{equation}
where $b^A_i$ is smooth on a smaller angular chart. All coefficients
and their spatial derivatives through order two are bounded for large
$r$, since $\mathfrak h'=r_*'-\gamma/r^2$ is a smooth function of
$1/r$ there. The coefficients of the compactified amplitudes and their
derivatives through order two are bounded up to $R=0$. The chain rule,
using $\partial_iR=-x_i/r^3$ and
$\partial_i y^A=r^{-1}b^A_i(x/r)$, gives polynomial bounds through
two Cartesian derivatives after the outgoing phase is removed. More
explicitly, at $t=0$,
\[
 h=e^{\ii\omega\mathfrak h(r)}r^2\bar h_\omega,
 \qquad f=e^{\ii\omega\mathfrak h(r)}\bar f_\omega,
\]
with the tensor components converted by
\eqref{eq:hyperboloidal-cartesian-coframe}. Differentiating the phase
through order two introduces only bounded factors involving
$\omega,\mathfrak h',\mathfrak h''$. A finite angular cover therefore
gives, for $|\alpha|\le2$ and all spacetime Cartesian components,
\begin{equation}\label{eq:hyperboloidal-cartesian-decay}
 |\partial_x^\alpha h_{ab}|+|\partial_x^\alpha f_{ab}|
             \le C_\alpha r^2e^{-\beta r_*},\qquad r\ge R_0.
\end{equation}
Since $r_*=r+2M\log r+O(1)$, this is bounded by
$C_{\alpha,\eta}e^{-\eta r}$ for every $0<\eta<\beta$.
The equations and mode relations are unchanged because
$\partial_\tau=T$ and $\partial_{\phi^\sharp}=\Phi$.
\end{proof}

The same proof permits finite conformal weights: it suffices at infinity
that $R^{N_h}\bar h_\omega$ and $R^{N_f}\bar f_\omega$ have $C^2$
coefficients up to $R=0$, for fixed nonnegative integers $N_h,N_f$.
Only the polynomial $r^2$ in
\eqref{eq:hyperboloidal-cartesian-decay} changes. The horizon and axis
conditions remain as stated.

The boundary class also admits regular changes of representative.
For a smooth modal vector field $Y$ through the horizon whose
$\tau$-amplitude is smooth at $R=0$ and tangent to that boundary,
$Y(R)/R$ has a smooth amplitude, and
\begin{equation}\label{eq:hyperboloidal-boundary-gauge}
 R^2\Lie_Yg=\Lie_Y\bar g-2\frac{Y(R)}R\bar g,\qquad
 \delta_YF=\Lie_YF.
\end{equation}
At infinity the background potential has the form
$A_{\rm em}=Q\,\dd R/R+A_{\rm reg}$ with $A_{\rm reg}$ smooth, so
$F=\dd A_{\rm reg}$ is smooth in the compactified coordinates.
Thus these transformations preserve the stated smooth boundary conditions.

\section{Overview of the proof}\label{sec:overview}

\subsection{From tensor modes to a radial system}

The first-order Newman--Penrose systems encode the coupled radiative fields.
Hintz's matrix integrating factor and a fixed projection put each spin system
in a two-component radial form, with angular operator $A_s(\omega)$ acting on
$\HH=L^2((0,\pi),\dd\theta;\mathbb C^2)$. Its zero-frequency spectrum
provides the two inequalities used in the transformed energy.

The tensor boundary conditions determine the admissible radial fields.
Smoothness in an ingoing frame gives their horizon powers, while the
Cartesian decay gives the weighted integrability needed for the transform.
These implications are established in Sections~\ref{sec:reduction}
and~\ref{sec:boundary}.

\subsection{The horizon extension and the frequency identity}

The rescaled radial fields extend as a
homogeneous distributional solution supported in $[r_+,\infty)$. At the
exceptional horizon exponent, a point-supported correction is determined
by an angular inverse. Section~\ref{sec:extension} constructs these
extensions before taking the Fourier--Laplace transform.

The transform and a scalar phase change give
\begin{equation}\label{eq:pencil-overview}
 (p_su')'+\bigl(-V_{0,s}+\omega L_{1,s}+\omega^2C_s\bigr)u=0.
\end{equation}
Here $p_s>0$, the form of $V_{0,s}$ is nonnegative by the angular
inequalities, and $L_{1,s}$ is self-adjoint. Strict subextremality gives
positivity of $C_s$ and decay at the infinite transform endpoint. The
boundary estimates justify integration by parts, yielding
\begin{equation}\label{eq:energy-overview}
 -E_0+\omega E_1+\omega^2E_2=0,\qquad
 E_0\ge0,\quad E_1\in\mathbb R,\quad E_2\ge0,
\end{equation}
with $E_2>0$ for a nonzero solution. Multiplication by $\bar\omega$ and
taking imaginary parts yield
\begin{equation}\label{eq:contradiction-overview}
 \beta\bigl(E_0+|\omega|^2E_2\bigr)=0.
\end{equation}
The term linear in $\omega$ contributes nothing to this imaginary-part
identity. Since $\beta>0$, the transformed field
vanishes. The first-order pair determines the second transformed field;
holomorphic uniqueness and Fourier injectivity recover both original
radiative systems.

\subsection{From a nonradiating perturbation to a common gauge vector}

Normalize the complex Maxwell two-form so that the divergence of its
background value $K_0$ is $3T$. Radiative vanishing preserves its conformal
Killing--Yano equation to first order. With the Ricci alignment supplied
by the Einstein--Maxwell equations, the variation $Y$ of the raised
divergence divided by three satisfies
\begin{equation}\label{eq:linearized-killing-overview}
 \Lie_Yg+\Lie_Th=0.
\end{equation}
The mode equation gives $X=-\mu^{-1}Y$ and $h=\Lie_Xg$. This tensorial
construction defines a global smooth vector with the required mode and
regularity properties.

For the same vector, $R=f-\Lie_XF$ satisfies the fixed-metric Maxwell
equations with zero linearized stress tensor. Non-null Maxwell algebra
makes $R$ a constant infinitesimal duality rotation of the background
field. Its nonzero temporal frequency forces $R=0$, completing the common
gauge representation.

\section{From tensor perturbations to the radiative systems}\label{sec:reduction}

The energy argument acts on radiative quantities extracted from the metric
and Maxwell perturbations. We construct these quantities here and put their
equations in a form that separates the radial coefficients from the angular
operator. The starting point is the first-order Newman--Penrose reduction and
matrix integrating factor of Hintz \cite{HintzSeparation}. We apply
that construction to the tensor modes of Definition~\ref{def:admissible},
retaining the angular variable throughout. A fixed matrix projection then
gives the two-component radial pair used in the subsequent analysis.

\subsection{The phantom frame and the radiative quantities}

For the Newman--Penrose calculation we use Hintz's signature $(+---)$, with
\begin{equation}\label{eq:source-signature}
 \widehat g=-g,\qquad \widehat h=-h,\qquad
 \widehat F=F,\qquad \widehat f=f.
\end{equation}
The orientation and curvature operator are fixed. The connection, covariant
Ricci tensor and Hodge star on two-forms are unchanged by this conversion;
the source Einstein equation is $\Ric(\widehat g)+2S_{\widehat g}(F)=0$,
where $S$ denotes the electromagnetic stress expression in
\eqref{eq:einstein-maxwell}.

Put $\zeta=r+\ii a\cos\theta$ and $\bar\zeta=r-\ii a\cos\theta$.
In the polar region $r>r_+$, $0<\theta<\pi$, use the Kinnersley frame
\begin{align}
 \ell&=\frac{(r^2+a^2)\partial_t+\Delta\partial_r+a\partial_\phi}{\Delta},
 \qquad
 n=\frac{(r^2+a^2)\partial_t-\Delta\partial_r+a\partial_\phi}{2\Sigma},
 \label{eq:principal-real-frame}\\
 m_{\rm NP}&=\frac{\ii a\sin\theta\,\partial_t+\partial_\theta
                   +\ii\csc\theta\,\partial_\phi}{\sqrt2\,\zeta}.
 \label{eq:principal-complex-frame}
\end{align}
It satisfies $\widehat g(\ell,n)=1$ and
$\widehat g(m_{\rm NP},\bar m_{\rm NP})=-1$.
The background middle Maxwell components are
\begin{equation}\label{eq:middle-maxwell}
 \Phi_1=\frac{Q}{2\bar\zeta^2},\qquad
 \widetilde\Phi_1=\frac{Q}{2\zeta^2}.
\end{equation}
Both are nonzero. Infinitesimal null rotations can therefore set the extreme
Maxwell variations to zero. This choice, usually called the phantom frame
\cite{Chandrasekhar},
incorporates the electromagnetic perturbation into the frame in which the
Weyl and connection variations are computed.

More explicitly, on a local frame $e_A$ with constant Gram matrix $\eta_{AB}$,
begin with
\begin{equation}\label{eq:frame-variation}
 \delta e_A=-\tfrac12\widehat h_A{}^Be_B,\qquad
 \widehat h_A{}^B=\eta^{BC}\widehat h(e_A,e_C).
\end{equation}
The Gram matrix is then preserved to first order, and the Maxwell components
vary by
\begin{equation}\label{eq:maxwell-frame-variation}
 \delta F_{AB}=f_{AB}-\tfrac12\widehat h_A{}^CF_{CB}
                       -\tfrac12\widehat h_B{}^CF_{AC}.
\end{equation}
In each spinor chirality, solve
$\delta\Phi_0+2u\Phi_1=0$ and $\delta\Phi_2+2v\Phi_1=0$ for the two
null-rotation parameters. The other chirality uses independent parameters
and $\widetilde\Phi_1$. This defines a complex-linear first variation of the
frame and its tensor components.

In this frame set
\begin{align}
 \psi_2&=\delta\Psi_0,&
 \psi_1&=\sqrt2\bar\zeta\,\delta\Psi_1,&
 \psi_{-1}&=\frac{\bar\zeta^3}{\sqrt2}\delta\Psi_3,&
 \psi_{-2}&=\bar\zeta^4\delta\Psi_4,
 \label{eq:radiative-weyl}\\
 k&=\frac{\delta\kappa_{\rm NP}}{\sqrt2\bar\zeta^2},&
 s_{\rm NP}&=\frac{\zeta\,\delta\sigma_{\rm NP}}{\bar\zeta^2},&
 \ell_{\rm NP}&=\frac{\bar\zeta\,\delta\lambda_{\rm NP}}2,&
 n_{\rm NP}&=\frac{\zeta\bar\zeta\,\delta\nu_{\rm NP}}{\sqrt2}.
 \label{eq:radiative-connection}
\end{align}
Here $\Psi_j$ are the source Weyl scalars, and
$\kappa_{\rm NP},\sigma_{\rm NP},\lambda_{\rm NP},\nu_{\rm NP}$ are the
extreme connection coefficients. The positive system contains
$(\psi_2,\psi_1,k,s_{\rm NP})$ and the negative system contains
$(\psi_{-2},\psi_{-1},n_{\rm NP},\ell_{\rm NP})$. Their sign
$s\in\{-1,1\}$ is distinct from the spinor chirality. Both chiralities of a
complex perturbation are retained in the frame construction.

\subsection{The equations induced by the tensor perturbation}

\begin{proposition}[Tensor-to-radiative reduction]\label{prop:tensor-radiative}
Let $(h,f)\in\mathcal S_{a,Q,m,\omega}$. The fields
\eqref{eq:radiative-weyl}--\eqref{eq:radiative-connection} are smooth in the
polar exterior and have the factor $e^{-\ii\omega t+\ii m\phi}$. Their
amplitudes satisfy Hintz's two first-order systems
\cite{HintzSeparation}, with radial and angular derivatives taken on these
amplitudes. They are complex-linear differential expressions in $(h,f)$,
using at most two derivatives of $h$ and one of $f$. Their constructions in
regular angular charts agree after returning to the polar frame. For a pure
gauge perturbation $(h,f)=(\Lie_Xg,\Lie_XF)$ all eight fields vanish.
\end{proposition}

\begin{proof}
Differentiate the connection and Weyl contractions in the frame
\eqref{eq:frame-variation}, followed by its phantom adjustment. The connection
uses first derivatives of $h$, and the curvature uses second derivatives.
The null-rotation parameters are algebraic in $h,f$ by
\eqref{eq:maxwell-frame-variation}. Their derivatives enter the connection
variation; in particular, differentiating the parameter along $\ell$
introduces first derivatives of $f$. This gives the stated differential
orders and smoothness.

The contracted Bianchi identity, with the Ricci tensor supplied by the
linearized Einstein equation, gives four equations for the Weyl variations.
Two curvature identities and two Maxwell commutator identities supply the
connection equations. Appendix~\ref{app:tensor-identities} records these
eight contractions and their rescalings. The electromagnetic terms involve
both middle Maxwell components in \eqref{eq:middle-maxwell}. Substituting
\eqref{eq:radiative-weyl}--\eqref{eq:radiative-connection} gives the two
first-order systems.

The background polar frame is invariant under the stationary and axial
flows. Naturality of the construction and \eqref{eq:mode-equations}
therefore give the factor $e^{-\ii\omega t+\ii m\phi}$ for every constructed
scalar. Set
\begin{equation}\label{eq:mode-coefficients}
 K=-(r^2+a^2)\omega+am,\qquad
 \widehat Q=-a\omega\sin\theta+m\csc\theta.
\end{equation}
On an amplitude $u(r,\theta)$, the four frame derivatives become
\begin{align}
 \mathbf Du&=\left(\partial_r+\frac{\ii K}{\Delta}\right)u,&
 \mathbf Nu&=-\frac{\Delta}{2\Sigma}
                   \left(\partial_r-\frac{\ii K}{\Delta}\right)u,
 \label{eq:radial-frame-derivatives}\\
 \boldsymbol\delta u&=\frac{(\partial_\theta-\widehat Q)u}{\sqrt2\,\zeta},&
 \overline{\boldsymbol\delta}u
              &=\frac{(\partial_\theta+\widehat Q)u}{\sqrt2\,\bar\zeta}.
 \label{eq:angular-frame-derivatives}
\end{align}
These are the modal restrictions of the tensor identities just obtained.
The product rule accounts for all derivatives of the rescaling factors.

On overlaps of regular angular charts, the frame, connection and Weyl
contractions transform together. Undoing the regular spin phase returns the
same polar fields as functions on the overlap, and hence the same radial
and angular derivatives. The equations consequently apply to the amplitudes
whose boundary behavior will be determined from the tensor hypotheses.

Finally, for a real vector field $X$, pull back the background fields and
principal frame by its local flow. The extreme Weyl and connection
components remain zero. This pulled-back frame and the constructed phantom
frame differ to first order by spin and boost transformations, since the
nonzero middle Maxwell components fix the off-diagonal null rotations.
Spin and boost transformations preserve the vanishing of the eight extreme
components. Complex linearity gives the assertion for complex $X$.
\end{proof}

\subsection{Hintz's integrating factor}

The principal radial-angular part of either first-order system is of
Dirac type. We use Hintz's chiral variables and integrating factor
\cite{HintzSeparation}. The following combinations diagonalize that principal part and
balance the gravitational and electromagnetic components:
\begin{align}
 y_\pm^{(+)}&=\Delta^{5/4}\sqrt{\sin\theta}
 \begin{pmatrix}
  \psi_2\pm\ii\Delta^{-1/2}\psi_1\\
  -2Q(k\pm\ii\Delta^{-1/2}s_{\rm NP})
 \end{pmatrix},\label{eq:y-positive}\\
 y_\pm^{(-)}&=\Delta^{-3/4}\sqrt{\sin\theta}
 \begin{pmatrix}
  \psi_{-2}\mp\ii\Delta^{1/2}\psi_{-1}\\
  2Q(n_{\rm NP}\mp\ii\Delta^{1/2}\ell_{\rm NP})
 \end{pmatrix}.\label{eq:y-negative}
\end{align}
All real powers of $\Delta$ use its positive value on the exterior.
Hintz's matrix integrating factor is
\begin{equation}\label{eq:integrating-matrix}
 \mathsf X=
 \begin{pmatrix}
 Q(\sqrt\Delta+a\sin\theta)/\zeta&-\ii(M-Q^2/\zeta)\\
 \ii(M-Q^2/\bar\zeta)&Q(\sqrt\Delta-a\sin\theta)/\bar\zeta
 \end{pmatrix},\qquad
 \det\mathsf X=-(M^2-Q^2).
\end{equation}
It is invertible throughout the exterior. For either spin sign define
\begin{equation}\label{eq:transformed-four-field}
 z_+=\operatorname{adj}(\mathsf X)y_+,\qquad
 z_-=\mathsf X^*y_-,\qquad z=(z_+,z_-)^{\mathsf t}.
\end{equation}
Hintz's integrating-factor identities \cite{HintzSeparation}
separate the radial and angular coefficients:
\begin{equation}\label{eq:four-component-system}
 \sqrt\Delta\,\partial_r z
   =\bigl(R_{0,s}\mathsf I+R_s\mathsf J+\mathcal A_s(\omega)\bigr)z.
\end{equation}
For later use, write
\begin{gather}
 D=M^2-Q^2,\qquad c=\frac{2Q^2}{D},\qquad
 b=c+2,\qquad d=\frac{2MQ}{D},\qquad c_0=\frac{3M}{2Q},
 \label{eq:reduction-constants}\\
 h_0=\frac{M^2+Q^2}{D}=1+c,\qquad k_0=d,\qquad
 h_0^2-k_0^2=1,\qquad k_0^2=c(c+2).
 \label{eq:reduction-constant-identities}
\end{gather}
Then
\begin{equation}\label{eq:radial-coefficients}
 \widetilde K=K-c\omega\Delta,\qquad
 R_{0,s}=\frac{3\Delta'}{4\sqrt\Delta}
                -\ii s\frac{\widetilde K}{\sqrt\Delta},\qquad
 R_s=-s\omega\frac{2Q(Mr-Q^2)}D+\ii c_0.
\end{equation}
The fixed matrices and angular expression are
\begin{gather}
 J=\begin{pmatrix}0&-1\\1&0\end{pmatrix},\qquad
 \mathsf I=\begin{pmatrix}0&I_2\\I_2&0\end{pmatrix},\qquad
 \mathsf J=\begin{pmatrix}0&-J\\J&0\end{pmatrix},
 \label{eq:fixed-matrices}\\
 \mathcal A_s(\omega)=
 \begin{pmatrix}\ii I_2\partial_\theta&\ii\Theta_s\\
                 -\ii\Theta_s&-\ii I_2\partial_\theta\end{pmatrix},
 \label{eq:angular-four-expression}\\
 \Theta_s=
 \left(\tfrac32\cot\theta+sm\csc\theta-sa h_0\omega\sin\theta\right)\sigma_3
 +\left(-c_0-sa k_0\omega\cos\theta\right)\sigma_1.
 \label{eq:theta-expression}
\end{gather}
Here $\sigma_j$ are the Pauli matrices. The angular operator enters
linearly in \eqref{eq:four-component-system}. This is the form in which we
will keep the angular dependence at complex frequency.

\subsection{A fixed two-component reduction}

The algebraic symmetry
\begin{equation}\label{eq:sector-symmetry}
 \mathsf S=\mathsf I\mathsf J=\operatorname{diag}(J,-J),\qquad
 \mathsf S^2=-I_4
\end{equation}
commutes with $\mathcal A_s$. The matrices $\mathsf I$ and $\mathsf J$
anticommute with $\mathcal A_s$ and exchange the two eigenspaces of
$\mathsf S$. We use these fixed eigenspaces to express the radial system
with two fields taking values in the same copy of $\mathbb C^2$.
Put
\begin{equation}\label{eq:sector-projections}
 E_+=\ker(\mathsf S-\ii I_4),\qquad
 P_+=\tfrac12(I_4-\ii\mathsf S),\qquad
 P_-=\tfrac12(I_4+\ii\mathsf S),
\end{equation}
and identify $E_+$ with $\mathbb C^2$ using the orthonormal basis
$(e_+,0)$, $(0,e_-)$, where
$e_+=(1,-\ii)^{\mathsf t}/\sqrt2$ and
$e_-=(1,\ii)^{\mathsf t}/\sqrt2$. Define
\begin{equation}\label{eq:canonical-fields}
 U=P_+z,\qquad V=\mathsf I P_-z,\qquad
 Z_1=\tfrac12(U+V),\qquad Z_2=\frac{V-U}{2\ii}.
\end{equation}

\begin{lemma}[Canonical radial pair]\label{lem:canonical-pair}
For either spin sign, let a radiative tuple solve the corresponding
first-order system of Hintz \cite{HintzSeparation}. Its canonical fields obey
\begin{align}
 \sqrt\Delta\,\partial_r Z_1
       &=R_{0,s}Z_1+(R_s-\ii A_s(\omega))Z_2,\label{eq:canonical-pair-one}\\
 \sqrt\Delta\,\partial_r Z_2
       &=-R_{0,s}Z_2+(R_s+\ii A_s(\omega))Z_1,\label{eq:canonical-pair-two}
\end{align}
where the restriction of $\mathcal A_s(\omega)$ to $E_+$ is
\begin{align}
 A_s(\omega)&=A_{s,0}+\omega B_s,\label{eq:angular-two-expression}\\
 A_{s,0}&=\ii\sigma_3\partial_\theta
       -\left(\tfrac32\cot\theta+sm\csc\theta\right)\sigma_2
       +c_0\sigma_1,\label{eq:angular-zero-expression}\\
 B_s&=sa\bigl(h_0\sin\theta\,\sigma_2
                         +k_0\cos\theta\,\sigma_1\bigr).
 \label{eq:angular-bounded-expression}
\end{align}
The change of variables is invertible on the polar exterior. In particular,
$Z_1=Z_2=0$ implies that all four radiative quantities of that spin system
vanish.
\end{lemma}

\begin{proof}
Matrix multiplication gives
$\mathcal A_s\mathsf I=-\mathsf I\mathcal A_s$ and
$\mathcal A_s\mathsf J=-\mathsf J\mathcal A_s$. On $E_+$ one has
$\mathsf Ju=\ii\mathsf Iu$ and
$\mathsf J\mathsf Iu=-\ii u$. Projecting
\eqref{eq:four-component-system} therefore gives
\[
 \sqrt\Delta\,U'=A_sU+(R_{0,s}-\ii R_s)V,\qquad
 \sqrt\Delta\,V'=(R_{0,s}+\ii R_s)U-A_sV.
\]
The definitions \eqref{eq:canonical-fields} yield
\eqref{eq:canonical-pair-one}--\eqref{eq:canonical-pair-two}. Restriction to
the displayed basis of $E_+$ gives
\eqref{eq:angular-two-expression}--\eqref{eq:angular-bounded-expression}.
The inverse relation is
\begin{equation}\label{eq:inverse-sector-transform}
 z=(Z_1-\ii Z_2)+\mathsf I(Z_1+\ii Z_2).
\end{equation}
The integrating matrix is invertible, and the sums and differences in
\eqref{eq:y-positive}--\eqref{eq:y-negative} recover each original field,
since $Q$, $\Delta$ and $\sin\theta$ are nonzero in this region.
\end{proof}

This projection is independent of frequency. It provides the pair for the
angular Hilbert space $\HH=L^2((0,\pi),\dd\theta;\mathbb C^2)$ used in the
proof overview. Its closed angular realization and the radial boundary
behavior are determined in the subsequent steps.

\section{Boundary conditions for the radial fields}\label{sec:boundary}

The canonical pair in Lemma~\ref{lem:canonical-pair} is determined by the
original tensors. We now determine its behavior at the two radial endpoints.
At the future horizon, smoothness is expressed in an ingoing frame and then
translated into explicit powers of $\Delta$ and the modal phase. At infinity,
the finite differential orders in Proposition~\ref{prop:tensor-radiative}
transfer the Cartesian decay to the canonical fields. These estimates also
give the horizon exponents and weighted integrability for the rescaled fields
used in the Fourier--Laplace argument.
We then obtain the same radial inputs directly from Hintz's outgoing
radiative boundary conditions.

Write $\varrho=r-r_+$ and $\delta=r_+-r_->0$. All complex powers of
$\varrho>0$ use the real logarithm. Fix the radial phase by
\begin{equation}\label{eq:boundary-phase}
 H(r)=\exp\!\left(\ii\left[-\omega r
       +\frac{K(r_+)}\delta\log(r-r_+)
       -\frac{K(r_-)}\delta\log(r-r_-)\right]\right).
\end{equation}
Then $H'/H=\ii K/\Delta$. The additive constants in the primitives
$r_*,\phi_*$ defining $v=t+r_*$ and
$\widetilde\phi=\phi+\phi_*$ can be chosen so that
$H=e^{-\ii\omega r_*+\ii m\phi_*}$.

\subsection{The canonical fields at the horizon and infinity}

\begin{proposition}[Tensor-induced boundary behavior]\label{prop:boundary}
Let $(h,f)\in\mathcal S_{a,Q,m,\omega}$ and let $Z_1^{(s)},Z_2^{(s)}$ be
its canonical fields. There are amplitudes
$F_{k,s}\in C^\infty(\mathbb R;\HH)$ such that, for every $\varrho>0$,
\begin{equation}\label{eq:canonical-horizon-factors}
 \begin{gathered}
 Z_k^{(s)}(r_++\varrho)
       =H(r_++\varrho)\Delta(r_++\varrho)^{q_{k,s}}F_{k,s}(\varrho),
 \\[3pt]
 \begin{array}{c|cc}
  s&q_{1,s}&q_{2,s}\\\hline
  +1&-1/4&-3/4\\
  -1& 3/4& 5/4
 \end{array}.
 \end{gathered}
\end{equation}
For some $\eta>0$, $R>r_+$, $C>0$ and integer $N\ge0$,
\begin{equation}\label{eq:canonical-infinity}
 \|Z_1^{(s)}(r)\|_{\HH}+\|Z_2^{(s)}(r)\|_{\HH}
                  \le Cr^N e^{-\eta r},\qquad r\ge R,\quad s=\pm1.
\end{equation}
The positive-side fields and their radial derivatives are the Hilbert-space
representatives of the fields constructed in Section~\ref{sec:reduction}.
\end{proposition}

\begin{proof}
In ingoing coordinates, the boosted principal frame is
\begin{align}
 L=\Delta\ell&=2(r^2+a^2)\partial_v+\Delta\partial_r
                                  +2a\partial_{\widetilde\phi},
 \label{eq:regular-horizon-real-frame}\\
 N=\Delta^{-1}n&=-\frac1{2\Sigma}\partial_r,\notag\\
 M_{\rm NP}&=\frac{\ii a\sin\theta\,\partial_v+\partial_\theta
               +\ii\csc\theta\,\partial_{\widetilde\phi}}{\sqrt2\zeta}.
 \label{eq:regular-horizon-complex-frame}
\end{align}
Use regular spin frames at the axes. This frame is smooth and nondegenerate
through the future horizon, and its middle Maxwell components remain
nonzero. The tensor extension therefore gives smooth first variations after
normalization and the phantom adjustment.

The Weyl components have boost weights equal to their indices. The boost
weights of $(k,s_{\rm NP},n_{\rm NP},\ell_{\rm NP})$ are
$(2,1,-2,-1)$ \cite{Chandrasekhar}. For the extreme connection projections, derivatives of the
boost multiply zero Gram entries, so these weights also hold for their first
variations. The modal factor transforms according to
\begin{equation}\label{eq:ingoing-mode-factor}
 e^{-\ii\omega t+\ii m\phi}
             =H^{-1}e^{-\ii\omega v+\ii m\widetilde\phi}.
\end{equation}
Consequently the fields
\begin{equation}\label{eq:smooth-raw-horizon-fields}
 \begin{gathered}
 H^{-1}\Delta^j\psi_j\ (j=\pm1,\pm2),\qquad
 H^{-1}\Delta^2k,\quad H^{-1}\Delta s_{\rm NP},\\
 H^{-1}\Delta^{-2}n_{\rm NP},\quad
 H^{-1}\Delta^{-1}\ell_{\rm NP}
 \end{gathered}
\end{equation}
have smooth regular-frame representatives at $r=r_+$.

It remains to pass these weights through the integrating factor and the
fixed projection. Split the matrices as
\begin{equation}\label{eq:integrating-matrix-split}
 \operatorname{adj}(\mathsf X)=\sqrt\Delta\,\mathsf X_1+\mathsf X_2,
 \qquad
 \mathsf X^*=\sqrt\Delta\,\mathsf X_1-\mathsf X_2,
\end{equation}
where $\mathsf X_1,\mathsf X_2$ are smooth through the horizon. In the sums
and differences defining $Z_1,Z_2$, the half powers from this splitting
combine with those in \eqref{eq:y-positive}--\eqref{eq:y-negative}.
After extracting the powers $q_{k,s}$ in
\eqref{eq:canonical-horizon-factors}, the remaining coefficient matrices
contain integer powers of $\Delta$ and are smooth at the horizon. The
explicit cancellations are given in Appendix~\ref{app:boundary-details}.
They are the matrix mechanism behind the horizon weights obtained by
Hintz \cite{HintzSeparation}.

At one fixed finite advanced time, a finite regular angular cover supplies a
common radial collar. The normalized representatives there have the form
$\sqrt{\sin\theta}\,g(\varrho,\theta)$ with $g$ smooth up to both angular
endpoints. Radial differentiation is valid in $\HH$, with derivative
represented by $\sqrt{\sin\theta}\,\partial_{\varrho}g$. Gluing the collar
to the exterior field and cutting off the continuation on the negative side
gives $F_{k,s}\in C^\infty(\mathbb R;\HH)$ without changing its values for
$\varrho>0$.

For infinity, work in a finite cover by regular angular charts. The frame
coefficients, phantom normalization, source rescalings and integrating
matrices, together with the finitely many background derivatives used in
the construction, have polynomial bounds in $r$. The radiative quantities
are linear expressions in derivatives of $h$ through order two and $f$
through order one. In these Cartesian coordinates $T=\partial_t$ has
constant components, so the modal relations replace time derivatives by
powers of $\mu$. Thus \eqref{eq:tensor-decay} controls all derivatives entering these
expressions. Each canonical field is thus bounded pointwise by
$Cr^Ne^{-\eta r}$, uniformly in angle. Integration in $\theta$ gives
\eqref{eq:canonical-infinity}. The regular-chart coefficient bounds and the
Hilbert differentiability argument are detailed in
Appendix~\ref{app:boundary-details}.
\end{proof}

\subsection{Horizon exponents and the rescaled radial system}

For the transform it is convenient to absorb the radial phase and powers
of $\Delta$ into a new pair. Put $G=He^{-\ii c\omega r}$ and set
\begin{align}
 v_+&=\Delta^{-5/4}GZ_2^{(+)},&
 j_+&=\Delta^{-3/4}GZ_1^{(+)},\label{eq:positive-adjoint-fields}\\
 v_-&=\Delta^{1/4}GZ_1^{(-)},&
 j_-&=\Delta^{3/4}GZ_2^{(-)}.\label{eq:negative-adjoint-fields}
\end{align}
Since $G'/G=\ii\widetilde K/\Delta$, the canonical pair gives
\begin{align}
 \Delta v_s'+U_sv_s&=(R_s+\ii sA_s(\omega))j_s,
       &U_s&=\frac{1+3s}{2}\Delta'-2\ii\widetilde K,
       \label{eq:adjoint-pair-first}\\
 j_s'&=(R_s-\ii sA_s(\omega))v_s.
       \label{eq:adjoint-pair-second}
\end{align}
This first-order form will be used for the supported extension and the
Fourier--Laplace transform.
At infinity, $G$ grows at most as $e^{(1+c)\beta r}$ times a polynomial.
The weight below compensates for this growth for every tensor decay rate
$\eta>0$, leaving the strict margin $\eta/2+\beta$ needed by the transform.

For the following statement let $\mathcal D_s^{\max}(\omega)$ denote the
maximal weak domain of the angular differential expression:
\begin{equation}\label{eq:maximal-angular-input-domain}
 \mathcal D_s^{\max}(\omega)
 =\{u\in\HH:A_s(\omega)u\text{ is represented in }\HH
                         \text{ distributionally on }(0,\pi)\}.
\end{equation}
The closed realization of this domain is treated in the angular analysis.

\begin{proposition}[Radial inputs for the transform]\label{prop:radial-inputs}
For the fields of Proposition~\ref{prop:boundary}, let
$\beta=\Impart\omega>0$ and define
\begin{equation}\label{eq:physical-horizon-exponent}
 \alpha_s=-\frac{1+3s}{2}+\frac{2\ii K(r_+)}\delta,
 \qquad
 \Repart\alpha_s=-\frac{1+3s}{2}+\frac\beta{\kappa_H}>-2.
\end{equation}
There are amplitudes $V_s,J_s\in C^\infty(\mathbb R;\HH)$ such that
\begin{equation}\label{eq:adjoint-horizon-factors}
 v_s(r_++\varrho)=\varrho^{\alpha_s}V_s(\varrho),\qquad
 j_s(r_++\varrho)=\varrho^{\alpha_s+1}J_s(\varrho),\qquad \varrho>0.
\end{equation}
On the positive radial interval, $v_s,j_s$ are smooth $\HH$-valued curves,
their values lie in $\mathcal D_s^{\max}(\omega)$, and
\eqref{eq:adjoint-pair-first}--\eqref{eq:adjoint-pair-second} hold in $\HH$.
With the decay rate $\eta$ of Proposition~\ref{prop:boundary}, for suitable
$C,R>0$ and an integer $N\ge0$,
\begin{equation}\label{eq:adjoint-infinity}
 \|v_s(r_++\varrho)\|_{\HH}+\|j_s(r_++\varrho)\|_{\HH}
 \le C\varrho^N e^{((1+c)\beta-\eta)\varrho},\qquad \varrho\ge R.
\end{equation}
If $\chi\in C_c^\infty(\mathbb R)$ equals one near zero, the common weight
\begin{equation}\label{eq:transform-weight-margin}
 \lambda=\frac\eta2-(1+c)\beta>-(c+2)\beta
\end{equation}
satisfies
\begin{equation}\label{eq:weighted-radial-integrals}
 \int_0^\infty e^{\lambda\varrho}
  \bigl(|1-\chi(\varrho)|\,\|v_s(r_++\varrho)\|_{\HH}
                  +\|j_s(r_++\varrho)\|_{\HH}\bigr)\,\dd\varrho<\infty.
\end{equation}
\end{proposition}

\begin{proof}
The phase \eqref{eq:boundary-phase} factors as
\begin{equation}\label{eq:smooth-horizon-phase}
 \begin{aligned}
 H(r_++\varrho)&=\varrho^{\ii K(r_+)/\delta}H_0(\varrho),\\
 H_0(\varrho)&=\exp\!\left(\ii\left[-\omega(r_++\varrho)
          -\frac{K(r_-)}\delta\log(\delta+\varrho)\right]\right).
 \end{aligned}
\end{equation}
Here $H_0$ is smooth and nonzero for $\varrho>-\delta$. Using
$\Delta=\varrho(\delta+\varrho)$ in
\eqref{eq:positive-adjoint-fields}--\eqref{eq:negative-adjoint-fields}
and Proposition~\ref{prop:boundary} gives
\eqref{eq:adjoint-horizon-factors}. The remaining radial factors are smooth
and nonzero on the horizon collar; their explicit expressions are recorded
in Appendix~\ref{app:boundary-details}. The collar extension above makes
$V_s,J_s$ smooth on $\mathbb R$ while preserving their positive-side values.
The real part of $\alpha_s$ follows
from $\kappa_H=\delta/(2(r_+^2+a^2))$. The factorization includes
$\alpha_+=-1$, whose distributional extension will be treated separately.

The smooth representatives give $v_s,j_s,v_s',j_s'\in\HH$ at each
positive radius. Rearranging the pointwise radial equations gives
\begin{align}
 \ii sA_s(\omega)v_s&=R_sv_s-j_s',\label{eq:angular-image-v}\\
 \ii sA_s(\omega)j_s&=\Delta v_s'+U_sv_s-R_sj_s.
 \label{eq:angular-image-j}
\end{align}
Their right sides belong to $\HH$. On the open angular interval the fields
are classically differentiable, so these are also their distributional
angular images. This proves membership in
\eqref{eq:maximal-angular-input-domain} and identifies the pointwise
equations with Hilbert-space equalities. Testing against compactly
supported angular vectors gives the weak radial pair as well.

At infinity, \eqref{eq:boundary-phase} gives
$|H(r)|\le Cr^{N_0}e^{\beta r}$ and hence
$|G(r)|\le Cr^{N_0}e^{(1+c)\beta r}$, for some integer $N_0\ge0$.
The powers of $\Delta$ have polynomial size there. Combining these facts
with \eqref{eq:canonical-infinity} and translating $r=r_++\varrho$ proves
\eqref{eq:adjoint-infinity}.

With the weight \eqref{eq:transform-weight-margin}, the weighted tails are
bounded by $C\varrho^Ne^{-\eta\varrho/2}$. The strict margin is
$\lambda+(c+2)\beta=\eta/2+\beta>0$. Near zero, the cutoff removes the
first term in \eqref{eq:weighted-radial-integrals}, and the second is
integrable because $\Repart(\alpha_s+1)>-1$ and $J_s$ is bounded.
Continuity controls the remaining compact interval.
\end{proof}

\subsection{The outgoing radiative boundary conditions}
\label{sec:outgoing-radiative}

The boundary estimates can also be obtained from the radiative fields
themselves. Fix $m\in\mathbb Z$, $\beta=\Impart\omega>0$, and a solution
of either first-order system of Hintz \cite{HintzSeparation}. We impose
the same outgoing conditions as in Hintz's real-frequency problem
\cite{HintzSeparation}, now at complex frequency, with the phase
\eqref{eq:boundary-phase}. For a polar amplitude $q$, write $w(q)$ for its
boost weight and $\mathfrak s(q)$ for its spin weight:
\begin{equation}\label{eq:outgoing-radiative-weights}
 \begin{array}{c|rrrrrrrr}
 q&\psi_2&\psi_1&k&s_{\rm NP}
        &\psi_{-2}&\psi_{-1}&n_{\rm NP}&\ell_{\rm NP}\\\hline
 w(q)&2&1&2&1&-2&-1&-2&-1\\
 \mathfrak s(q)&2&1&1&2&-2&-1&-1&-2
 \end{array}.
\end{equation}
Only the four amplitudes in the chosen system are required. They are smooth
for $r>r_+$, and the normalized amplitudes
\begin{equation}\label{eq:outgoing-radiative-horizon}
 q_H=H^{-1}\Delta^{w(q)}q
\end{equation}
extend smoothly through $r=r_+$ as spin-weighted fields. Here smoothness
is joint in the radial variable and regular angular coordinates. For an
amplitude $q$ of the $m$th mode, axis regularity means that
$e^{\ii(m+\mathfrak s(q))\phi}q$ is smooth at the north pole and
$e^{\ii(m-\mathfrak s(q))\phi}q$ is smooth at the south pole. For $q_H$
the same conditions use the ingoing azimuth $\widetilde\phi$ on its
horizon collar. At infinity there is a fixed $C$ such that, for all
integers $j,k\ge0$,
\begin{equation}\label{eq:outgoing-radiative-infinity}
 \sup_{0<\theta<\pi}
 \bigl|(r\partial_r)^j\partial_\theta^k(Hq)(r,\theta)\bigr|
       \le C_{jk}r^C,\qquad r\ge R.
\end{equation}

\begin{proposition}[Outgoing radiative inputs]\label{prop:outgoing-inputs}
A solution satisfying these outgoing conditions has the canonical horizon
factorization \eqref{eq:canonical-horizon-factors} and the canonical decay
\eqref{eq:canonical-infinity} with $\eta=\beta$. Its rescaled fields satisfy
all the conclusions of Proposition~\ref{prop:radial-inputs}, with
\begin{equation}\label{eq:outgoing-transform-margin}
 \lambda_{\rm out}=-(c+\tfrac12)\beta,
 \qquad \lambda_{\rm out}+(c+2)\beta=\tfrac32\beta>0.
\end{equation}
\end{proposition}

\begin{proof}
The transformations in Lemma~\ref{lem:canonical-pair} apply directly to the
chosen radiative system. The horizon weights in
\eqref{eq:outgoing-radiative-weights} are exactly those in
\eqref{eq:smooth-raw-horizon-fields}. Undoing the smooth, nonzero
$\zeta$ factors in \eqref{eq:radiative-weyl}--\eqref{eq:radiative-connection}
therefore gives the smooth inputs $u_\pm$ of
\eqref{eq:raw-horizon-transport}. The algebraic formulas
\eqref{eq:explicit-Z1-positive}--\eqref{eq:explicit-Z2-negative} yield
\eqref{eq:canonical-horizon-factors} for these inputs as well.

To verify the Hilbert-space assertion at the axes, restrict the regular
spin representatives to a meridian. They are smooth up to
$\theta=0,\pi$, with radial derivatives uniformly bounded on compact
collars. The coefficient matrices in the four explicit formulas have
the same property. Thus the normalized canonical amplitudes have the form
$\sqrt{\sin\theta}\,g(\varrho,\theta)$, and
\[
 \|\sqrt{\sin\theta}\,\partial_\varrho^j g(\varrho,\theta)\|_{\HH}^2
 \le 2\sup_{0\le\theta\le\pi}
                 |\partial_\varrho^j g(\varrho,\theta)|^2.
\]
Taylor's formula proves smoothness in $\HH$. A finite angular cover gives
a common collar; extending its normalized amplitudes to negative
$\varrho$ as in Appendix~\ref{app:boundary-details} gives
$F_{k,s}\in C^\infty(\mathbb R;\HH)$. The same argument gives Hilbert
smoothness on every compact exterior radial interval. Substitution in
\eqref{eq:normalized-adjoint-v}--\eqref{eq:normalized-adjoint-j} then gives
$V_s,J_s\in C^\infty(\mathbb R;\HH)$ and the exponent
\eqref{eq:physical-horizon-exponent}.

For infinity, the identity $r_++r_-=2M$ in
\eqref{eq:boundary-phase} gives
\begin{equation}\label{eq:outgoing-phase-asymptotics}
 H(r)=e^{-\ii\omega r}r^{-2\ii M\omega}h_\infty(r^{-1}),
\end{equation}
where $h_\infty$ is smooth and nonzero near zero. In particular,
$|H^{-1}|\le Cr^{N_0}e^{-\beta r}$ for large $r$.
All matrix and scalar factors between $q$ and $Z_k$ have polynomial
radial bounds, uniformly in angle, and the factor
$\sqrt{\sin\theta}$ is bounded. Equation~\eqref{eq:outgoing-radiative-infinity}
with $j=k=0$ consequently implies
\[
 \|Z_1(r)\|_{\HH}+\|Z_2(r)\|_{\HH}
                      \le Cr^N e^{-\beta r}.
\]
Using $|G|\le Cr^{N_1}e^{(1+c)\beta r}$ in the rescaling gives
\begin{equation}\label{eq:outgoing-rescaled-growth}
 \|v_s(r_++\varrho)\|_{\HH}+\|j_s(r_++\varrho)\|_{\HH}
                      \le C\varrho^N e^{c\beta\varrho},\qquad \varrho\ge R.
\end{equation}
Multiplication by $e^{\lambda_{\rm out}\varrho}$ bounds the tails by
$C\varrho^N e^{-\beta\varrho/2}$. Near zero, $j_s$ is integrable since
$\Repart(\alpha_s+1)>-1$, while the cutoff removes $v_s$.
This proves \eqref{eq:weighted-radial-integrals} with
$\lambda=\lambda_{\rm out}$.

Finally, the canonical equations and rescaling hold pointwise on the polar
exterior. Their rearrangements
\eqref{eq:angular-image-v}--\eqref{eq:angular-image-j} have right sides in
$\HH$ by radial Hilbert smoothness. They therefore give the weak angular
images in $\HH$, proving membership in $\mathcal D_s^{\max}(\omega)$ and
the Hilbert-space radial equations.
\end{proof}

\section{The angular inequalities}\label{sec:angular}

The transformed energy will involve the angular operator only through its
zero-frequency part. We need two inequalities: the usual gap controls the
coefficient growing along the transform ray, and a second polynomial
inequality controls its finite endpoint. The zero-frequency spectrum is
explicit; the point relevant here is to use it on the weak domain already
supplied by the radial inputs.

For a related singular first-order angular problem on Kerr--Newman, see
the analysis of the Chandrasekhar--Page operator for the Dirac equation
by Batic, Schmid and Winklmeier \cite{BaticSchmidWinklmeier}.

Throughout, the inner product on $\HH$ is conjugate-linear in its first
entry. Fix $s=\pm1$, and abbreviate $A_s(\omega)$ to $A(\omega)$ when the
sign is understood.

\begin{proposition}[Angular realization]\label{prop:angular-domain}
The closure $A_{s,0}$ of \eqref{eq:angular-zero-expression} on
$C_c^\infty((0,\pi);\mathbb C^2)$ is self-adjoint, has compact resolvent,
and has domain
\begin{equation}\label{eq:angular-domain}
 \mathcal D_s=\{u\in\HH:A_{s,0}u\in\HH\text{ in the distributional sense}\}.
\end{equation}
For every complex $\omega$, $A_s(\omega)$ is closed on $\mathcal D_s$,
has the same compact smooth core, and satisfies
$A_s(\omega)^*=A_s(\bar\omega)$. Moreover,
\begin{align}
 B_s^2&=a^2\bigl(c(c+2)+\sin^2\theta\bigr)I,
                                      \label{eq:B-square}\\
 A_{s,0}B_s+B_sA_{s,0}
 &=-2ah_0mI+sa\bigl(3\cos\theta I+h_0\cos\theta\sigma_1
                            +d\sin\theta\sigma_2\bigr)=:\mathcal V_s,
                                      \label{eq:anticommutator}\\
 \Dom A_s(\omega)^2&=\Dom A_{s,0}^2,\qquad
 A_s(\omega)^2=A_{s,0}^2+\omega\mathcal V_s+\omega^2B_s^2.
                                      \label{eq:square-domain}
\end{align}
The anticommutator identity holds on $\mathcal D_s$, which is preserved
by $B_s$.
\end{proposition}

\begin{proof}
The endpoint and core argument is given in Appendix~\ref{app:angular}.
It identifies the closure with the maximal weak domain, including the
critical half-integer endpoints. This proves the domain used in
Propositions~\ref{prop:radial-inputs} and~\ref{prop:outgoing-inputs}.
The compact resolvent follows from
the basis constructed below. This realization agrees with the restriction
to $E_+$ of the angular operator in Lemma~1 of Hintz \cite{HintzSeparation}.

Pauli multiplication gives \eqref{eq:B-square} and
\eqref{eq:anticommutator} on the compact core. In the latter identity the
angular derivative terms cancel. Its right side is a bounded Hermitian
multiplier. If $u_j\to u$ in the graph norm of $A_{s,0}$, then
\[
 B_su_j\to B_su,\qquad
 A_{s,0}B_su_j=\mathcal V_su_j-B_sA_{s,0}u_j
             \to\mathcal V_su-B_sA_{s,0}u.
\]
Closedness proves domain preservation and the identity on $\mathcal D_s$.
Bounded perturbation gives closedness and the adjoint formula for
$A_s(\omega)$. Since $B_s\mathcal D_s\subset\mathcal D_s$,
$A_s(\omega)u\in\mathcal D_s$ is equivalent to
$A_{s,0}u\in\mathcal D_s$; expanding the two successive applications
proves \eqref{eq:square-domain}.
\end{proof}

\begin{proposition}[Zero-frequency spectrum and energy inequalities]
\label{prop:angular-gaps}
For fixed $m$ and either sign, the spectrum of $A_{s,0}$ consists of
\begin{equation}\label{eq:zero-spectrum}
 \left\{\pm\sqrt{c_0^2+(\ell-1)(\ell+2)}:
       \ell\ge\max(|m|,2),\ \ell\in\mathbb Z\right\},
\end{equation}
and, when $|m|\le1$, one additional eigenvalue $-c_0$. All these
eigenvalues are simple and their eigenvectors form an orthonormal basis.
On $\mathcal D_s$, as quadratic forms,
\begin{equation}\label{eq:two-gaps}
 A_{s,0}^2-c_0^2\ge0,\qquad
 b(A_{s,0}^2-c_0^2)-dA_{s,0}+\tfrac{3s}{2}b\ge0.
\end{equation}
The second form is strictly positive on nonzero vectors for $s=+1$.
\end{proposition}

\begin{proof}
For $n=sm$, diagonalizing $\sigma_1$ puts
$D_0=A_{s,0}-c_0\sigma_1$ in the form
\[
 D_0(f,g)=(\ii q_-g,\ii q_+f),\qquad
 q_\pm=\partial_\theta\pm(\tfrac32\cot\theta+n\csc\theta).
\]
The square has two scalar sectors with eigenvalues
$\Lambda_\ell=(\ell-1)(\ell+2)$. The first-order operator pairs their
positive levels, with matrix
\begin{equation}\label{eq:paired-angular-matrix}
 \begin{pmatrix}c_0&\sqrt{\Lambda_\ell}\\
                 \sqrt{\Lambda_\ell}&-c_0\end{pmatrix}.
\end{equation}
The only unpaired state is the $\sigma_1=-1$ zero mode of $D_0$,
present for $|m|\le1$. The domain and completeness calculations are in
Appendix~\ref{app:angular}. The paired eigenvalues also appear in
the work of Destounis, Cardoso and Hintz \cite{DestounisCardosoHintz}.
The coarse gap and its equality case are given by Hintz's Lemma~2
\cite{HintzSeparation}.
The projection onto $E_+$ in Lemma~\ref{lem:canonical-pair} fixes the sign
of the unpaired level as $-c_0$. This sign enters the second inequality:
its spectral polynomial vanishes at $-c_0$ for $s=-1$, whereas at $+c_0$
it would be negative.

For the second inequality put $q=Q/M\in(0,1)$. Since $d/b=q$ and
$c_0q=3/2$, its spectral polynomial divided by $b$ factors as
\begin{align*}
 \lambda^2-c_0^2-q\lambda-\tfrac32
   &=(\lambda+c_0)(\lambda-c_0-q),&&s=-1,\\
 \lambda^2-c_0^2-q\lambda+\tfrac32
   &=(\lambda-c_0)(\lambda+c_0-q),&&s=+1.
\end{align*}
Every positive paired level exceeds $c_0+q$, because
\[
 (c_0^2+4)-(c_0+q)^2=1-q^2>0.
\]
The negative paired levels have the required sign as well. At $-c_0$
the two polynomials are respectively $0$ and $3$. Parseval's identity
extends these inequalities to $\mathcal D_s$:
$\langle u,A_{s,0}^2u\rangle$ here denotes the form
$\|A_{s,0}u\|^2$.
\end{proof}

\section{A homogeneous extension through the horizon}\label{sec:extension}

The Fourier transform will be applied to the radial pair
\eqref{eq:adjoint-pair-first}--\eqref{eq:adjoint-pair-second}, extended
with support in $[r_+,\infty)$. The extension must preserve both
equations: a boundary source would enter the transformed energy identity.
The horizon powers in Proposition~\ref{prop:radial-inputs} permit an
explicit construction. At the one exceptional exponent, an angular inverse
determines the point-supported correction.
The construction follows the distributional extension of Hintz
\cite{HintzSeparation} and the intertwining approach of Petersen and Vasy
\cite{PetersenVasy}.
In the upper half-plane the exceptional exponent is $\alpha_+=-1$.
Hintz's real-axis construction \cite{HintzSeparation} treats $\alpha_+=-2$.

\begin{lemma}[A polynomial radial identity]\label{lem:third-order}
Every weak solution $(v_s,j_s)$ of the rescaled radial system satisfies
\begin{equation}\label{eq:third-order}
 \mathcal P_sv_s=0,\qquad
 \mathcal P_s=\partial_r^2(\Delta\partial_r+U_s)
       -(R_s^2+A_s(\omega)^2)\partial_r-(3R_s-\ii sA_s(\omega))R_s'.
\end{equation}
\end{lemma}
\begin{proof}
Differentiate the first equation twice, use the second, and note that
$R_s''=0$. The result is
\[
 \partial_r^2[(R_s+\ii sA_s)j_s]
  =(3R_s-\ii sA_s)R_s'v_s+(R_s^2+A_s^2)v_s'.
\]
This is an identity against compact radial and angular tests; the
angular operator acts only on the angular variable.
\end{proof}

The scalar version of \eqref{eq:third-order} and its Fourier transform
appear in Hintz's real-axis argument \cite{HintzSeparation}. We use their
operator-valued form.

\begin{lemma}[The exceptional angular inverse]\label{lem:exceptional-inverse}
At $\omega=m\Omega_H+\ii\kappa_H$, the operator
\begin{equation}\label{eq:exceptional-L}
 \mathcal L_H=R_+(r_+)-\ii A_+(\omega):\mathcal D_+\longrightarrow\HH
\end{equation}
is bijective, with bounded inverse in the graph norm.
\end{lemma}
\begin{proof}
Put $q_H=2Q(Mr_+-Q^2)/(M^2-Q^2)$ and $B_* = ah_0$.
A normalized kernel vector would satisfy
$A_+(\omega)u=(c_0+\ii q_H\omega)u$. Pairing this equality using
$A_+(\omega)^*=A_+(\bar\omega)$ gives
\[
 (c_0+\ii q_H\omega)^2=t_0+\omega t_1+\omega^2t_2,
 \quad t_0\ge c_0^2,\quad t_1\in\mathbb R,\quad 0\le t_2\le B_*^2.
\]
Here $t_0=\|A_{+,0}u\|^2$,
$t_1=2\Repart\langle A_{+,0}u,B_+u\rangle$, and
$t_2=\|B_+u\|^2$. Taking real part minus
$(\Repart\omega/\Impart\omega)$ times imaginary part implies
\[
 (\Impart\omega)(q_H^2+B_*^2)\ge2c_0q_H.
\]
At $\Impart\omega=\kappa_H$ the strict reverse inequality holds by
\eqref{eq:exceptional-positive-polynomial} in
Appendix~\ref{app:exceptional}. This proves injectivity.
Since $A_{+,0}^{-1}:\HH\to\mathcal D_+$ is compact as a map into
$\HH$, factoring \eqref{eq:exceptional-L} through $A_{+,0}$ makes it
a compact perturbation of an isomorphism. Its index is zero, so
injectivity proves surjectivity.
\end{proof}

\begin{proposition}[Supported homogeneous pair]\label{prop:extension}
For either spin sign, the fields of
Proposition~\ref{prop:radial-inputs} or~\ref{prop:outgoing-inputs}
have extensions $(\mathsf v_s,\mathsf j_s)$ supported in $[r_+,\infty)$
which solve the rescaled radial system distributionally. Each extension is a finite
sum of derivatives of locally integrable $\HH$-valued functions supported
in that half-line. Its coefficients have finite exponentially weighted
$L^1$ norms for every weight $\sigma<\lambda$, where $\lambda$ is given
by \eqref{eq:transform-weight-margin} or
\eqref{eq:outgoing-transform-margin}, respectively.
\end{proposition}

\begin{proof}
Use $\varrho=r-r_+$ and suppress the spin subscript. Write
$v=\varrho^\alpha V$, $j=\varrho^{\alpha+1}J$. Substitution in the
radial pair gives the smooth amplitude equations
\begin{equation}\label{eq:amplitude-pair}
 (R+\ii sA)J=d_0V'+b_0V,\qquad
 (R-\ii sA)V=(\alpha+1)J+\varrho J',
\end{equation}
where $d_0=\delta+\varrho$ and
$b_0=(\alpha d_0+U)/\varrho$ is smooth. Solving for the angular images
and using the maximal weak domain proves that $V,J$ are smooth in the
first angular graph norm up to $\varrho=0$. Indeed their graph
coordinates are smooth in $\HH\oplus\HH$; closedness applies to
limits and difference quotients.

If $\alpha\ne-1$, define the scalar distributions
\begin{equation}\label{eq:homogeneous-distributions}
 T_\alpha=\varrho_+^{\alpha+1},\qquad
 X_\alpha=\frac{\partial_\varrho T_\alpha}{\alpha+1}.
\end{equation}
Since $\Repart\alpha>-2$, $T_\alpha$ is locally integrable, and
\[
 T_\alpha'=(\alpha+1)X_\alpha,\qquad
 \varrho X_\alpha=T_\alpha,\qquad
 \varrho X_\alpha'=\alpha X_\alpha.
\]
The extensions are
\begin{equation}\label{eq:generic-extension}
 \mathsf v=X_\alpha V,\qquad \mathsf j=T_\alpha J.
\end{equation}
Using $U=-\alpha d_0+\varrho b_0$ and
\eqref{eq:amplitude-pair}, their two equations follow by the product
rule. Locally the first distribution acts by
\[
 (X_\alpha V)(\varphi)
 =-\frac1{\alpha+1}\int_0^\infty
       \varrho^{\alpha+1}(V\varphi'+V'\varphi)\,\dd\varrho.
\]
This uses only the positive-side amplitudes. Patch the local extension
with the original pair away from the horizon.

The remaining case is $s=+1$, $\alpha=-1$, at the frequency of
Lemma~\ref{lem:exceptional-inverse}. The second amplitude equation and
closedness give $\mathcal L_HV(0)=0$, hence $V(0)=0$. Thus
\[
 v=V/\varrho=\int_0^1 V'(t\varrho)\,\dd t
\]
extends smoothly. Let $v_e,j_e$ be the ordinary zero extensions. Then
\[
 j_e'-(R_+-\ii A_+)v_e=J(0)\delta_{r_+},\qquad
 (\Delta\partial_r+U_+)\delta_{r_+}=0,
\]
the latter identity using $U_+(r_+)=\Delta'(r_+)$. Consequently
\begin{equation}\label{eq:exceptional-extension}
 C_H=\mathcal L_H^{-1}J(0),\qquad
 \mathsf v=v_e+C_H\delta_{r_+},\qquad \mathsf j=j_e
\end{equation}
solves both homogeneous equations.

To check the coefficient class, take a compact horizon cutoff $\chi$.
For \eqref{eq:generic-extension}, in the centered coordinate,
\begin{align*}
 G&=\frac{T_\alpha\chi V}{\alpha+1},\\
 H_1&=\varrho_+^\alpha(1-\chi)V
           -\frac{T_\alpha(\chi'V+\chi V')}{\alpha+1},
 \qquad \mathsf v=G'+H_1.
\end{align*}
The differentiated amplitude is under a compact cutoff. At the
exceptional exponent use
$G=\chi\mathbf1_{[0,\infty)}C_H$ and
$H_1=\mathbf1_{[0,\infty)}(V/\varrho)-\chi'\mathbf1_{[0,\infty)}C_H$.
All compact terms are integrable, and the tails and $\mathsf j$ have
the weighted bounds \eqref{eq:weighted-radial-integrals}. Translation
back to $r$ gives the claimed support and weights.
\end{proof}

\section{The transform and the quadratic frequency identity}\label{sec:energy}

The exclusion of growing radiative fields follows from a quadratic identity
in $\omega$. We first state the radial uniqueness result in the class
containing the supported fields just constructed. Its proof keeps the
angular operator on $\HH$ throughout.

A \emph{weighted finite-order distribution} with threshold $\lambda$ is a
distribution of the form $S=\sum_{k=0}^N\partial_r^kg_k$, where each
$g_k$ is $\HH$-valued, supported in $[r_+,\infty)$, and satisfies
\begin{equation}\label{eq:source-class}
 \int_{r_+}^\infty e^{\sigma r}\|g_k(r)\|\,\dd r<\infty
               \quad\hbox{for every }\sigma<\lambda.
\end{equation}
Polynomial multiplication preserves this class, by
$r\partial_rS=\partial_r(rS)-S$ and the strict exponential margin.
The angular equations for such distributions are tested against
$\psi\in C_c^\infty((0,\pi);\mathbb C^2)$, using
$\langle A_s(\bar\omega)\psi,\cdot\rangle$ for the weak image.

\begin{proposition}[Radial uniqueness]\label{prop:radial-uniqueness}
Let $\Impart\omega=\beta>0$. If weighted finite-order distributions
$(\mathsf v,\mathsf j)$ solve the rescaled radial system and their threshold satisfies
$\lambda>-(c+2)\beta$, then $\mathsf v=\mathsf j=0$.
\end{proposition}

\subsection{The quadratic equation}

For $\Impart z<\lambda$ define
\begin{equation}\label{eq:source-transform}
 \widehat S(z)=\sum_{k=0}^N(\ii z)^k
           \int_{r_+}^\infty e^{-\ii zr}g_k(r)\,\dd r.
\end{equation}
It is holomorphic. On each horizontal line $z=t+\ii\sigma$, this is
the Fourier transform of $e^{\sigma r}S$; hence it depends only on
the distribution $S$. Appendix~\ref{app:transform} gives the
representation and differentiation details.

Set, on the ray $x<-c-2$,
\begin{equation}\label{eq:ray-transforms}
 \mathscr V(x)=\widehat{\mathsf v}(\omega x),\qquad
 \mathscr J(x)=\widehat{\mathsf j}(\omega x).
\end{equation}
The threshold places the finite endpoint strictly inside the holomorphy
half-plane. Fourier transformation of \eqref{eq:third-order}, followed by
the phase change
\begin{equation}\label{eq:transform-phase}
 \chi=M[x-2\log|x+c+2|],\qquad u=e^{\ii\omega\chi}\mathscr V,
\end{equation}
gives the quadratic equation
\begin{equation}\label{eq:quadratic-strong}
 (p_su')'+(-V_{0,s}+\omega L_{1,s}+\omega^2C_s)u=0.
\end{equation}
The coefficient calculation is given in Appendix~\ref{app:transform}.
Before the phase change, these are the Fourier coefficients in
Eqs.~(18)--(19) of Hintz \cite{HintzSeparation}, with transform variable $z=\omega x$,
$\xi_0=c\omega$, and separation constant replaced by $A_s(\omega)$.
The forms of $p_s$, $V_{0,s}$ and $C_s$ used for positivity are displayed
below; the linear coefficient $L_{1,s}$ is the Hermitian multiplier in
\eqref{eq:linear-form}.

\subsection{The angular domain after transformation}

We justify the angular square in \eqref{eq:quadratic-strong} using the
first-order pair. Put $R_s=\gamma_1r+\gamma_0$, where
$\gamma_1=-s\omega d\ne0$. Transforming the second equation gives
\begin{equation}\label{eq:first-transform-graph}
 \ii sA_s(\omega)\mathscr V
   =\frac{\ii\gamma_1}{\omega}\mathscr V'
                       +\gamma_0\mathscr V-\ii\omega x\mathscr J.
\end{equation}
Transforming the first equation likewise represents $A_s(\omega)\mathscr J$
by an $\HH$-valued holomorphic expression in the transforms and their
derivatives. The maximal weak domain therefore puts both transforms in
$\mathcal D_s$. Their graph coordinates are holomorphic; closedness
then keeps their derivatives in the graph. Applying the same equations
once more gives $\mathscr V\in\Dom A_s(\omega)^2$.

For the estimates below we need more than pointwise domain membership.
The first and second angular images are themselves transforms of
weighted finite-order distributions obtained from the original pair by radial
operations. Formula~\eqref{eq:graph-source-formulas} in
Appendix~\ref{app:transform} provides these distributions explicitly. By
\eqref{eq:square-domain}, $\mathscr V$ thus has a holomorphic lift to
$\Dom A_{s,0}^2$ with norm
\[
 \|w\|_{(2)}=\|w\|+\|A_{s,0}w\|+\|A_{s,0}^2w\|.
\]
Equation~\eqref{eq:quadratic-strong} is consequently a strong $\HH$
equation, and all its angular pairings have their usual meaning.

\subsection{Positivity}

Put $y=-x-c>2$. Direct simplification gives
\begin{align}
 p_s&=\frac{(y-2)y^{1-3s}}{y+c}>0,
                                      \label{eq:p-positive}\\
 V_{0,s}&=\frac{y^{-3s}}{(y+c)^2}
       [(y+c)(A_{s,0}^2-c_0^2)-dA_{s,0}+\tfrac{3s}{2}b]\ge0,
                                      \label{eq:V-positive}\\
 C_s&=\frac{y^{-3s}}{y+c}\mathcal W(y,\theta),\label{eq:C-positive}\\
 \mathcal W(y,\theta)
   &=(M^2-a^2-Q^2)y^2+\frac{2M^2y^2}{y-2}
                       +a^2(2y-\sin^2\theta)>0.\label{eq:W-positive}
\end{align}
The sign of $V_{0,s}$ follows by writing $y+c=b+(y-2)$ and using
both forms in \eqref{eq:two-gaps}. The multiplier $L_{1,s}$ in
\eqref{eq:linear-form} is self-adjoint:
its scalar coefficients are real and $\mathcal V_s,B_s$ are Hermitian.
Thus $\langle u,L_{1,s}u\rangle$ is real, while the constant and quadratic
coefficients have the signs needed for the energy identity.

\subsection{Endpoint estimates and exclusion}

At $y=2$, holomorphy of the distribution transforms and their square-domain
lift gives boundedness. Since
\[
 |e^{\ii\omega\chi}|=e^{M\beta(y+c)}(y-2)^{2M\beta},
\]
we have
\begin{equation}\label{eq:finite-endpoint}
 \|u\|_{(2)}=O((y-2)^{2M\beta}),\qquad
 \|u'\|=O((y-2)^{2M\beta-1}).
\end{equation}
Here $p_s$ has a simple zero and $C_s$ a simple pole. The worst
energy density is $O((y-2)^{4M\beta-1})$, and
$p_s\langle u,u'\rangle\to0$.

For the infinite endpoint, support in $[r_+,\infty)$ gives, for each
finite-order distribution and its transform derivatives,
\begin{equation}\label{eq:support-transform-estimate}
 \|\widehat S(z)\|\le C(1+|z|)^N e^{r_+\Impart z},
                     \qquad \Impart z\le\sigma_*<\lambda.
\end{equation}
Indeed this follows first from the weighted integral of each coefficient;
differentiation inserts powers of $r$ and distributional derivatives insert powers
of $z$. The formulas for the angular images give the same estimate in
$\|\cdot\|_{(2)}$. On $z=\omega(-y-c)$, combining it with the phase
therefore bounds $\|u\|_{(2)}+\|u'\|$ by a polynomial times
\begin{equation}\label{eq:infinite-endpoint}
 e^{-\beta(r_+-M)y},\qquad r_+-M=\sqrt{M^2-a^2-Q^2}>0.
\end{equation}
All energy integrals converge and the boundary pairing vanishes here
as well.

Pair \eqref{eq:quadratic-strong} with $u$ and integrate in $x$. The
endpoint estimates justify integration by parts and give
\begin{equation}\label{eq:energy-identity}
 -E_0+\omega E_1+\omega^2E_2=0,
\end{equation}
where
\begin{align}
 E_0&=\int_{-\infty}^{-c-2}
       [p_s\|u'\|^2+\langle u,V_{0,s}u\rangle]\,\dd x\ge0,
                                            \label{eq:E-zero}\\
 E_1&=\int_{-\infty}^{-c-2}\langle u,L_{1,s}u\rangle\,\dd x\in\mathbb R,
                                            \label{eq:E-one}\\
 E_2&=\int_{-\infty}^{-c-2}\langle u,C_su\rangle\,\dd x\ge0.
                                            \label{eq:E-two}
\end{align}
By \eqref{eq:W-positive}, $E_2>0$ if $u$ is nonzero. Multiplying
\eqref{eq:energy-identity} by $\bar\omega$ and taking imaginary parts
now gives
\begin{equation}\label{eq:positive-contradiction}
 \beta(E_0+|\omega|^2E_2)=0.
\end{equation}
Hence $u=0$, and $\mathscr V=0$ on the ray.

The holomorphic identity theorem, after testing by continuous linear
functionals on $\HH$, gives $\widehat{\mathsf v}=0$ throughout its
half-plane. Equation~\eqref{eq:first-transform-graph} then gives
$\mathscr J=0$ because $\omega x\ne0$, and the same argument yields
$\widehat{\mathsf j}=0$. On a horizontal line these are Fourier
transforms of the weighted tempered distributions. Fourier injectivity \cite{MelroseMicrolocal}
and removal of the exponential weight give
$\mathsf v=\mathsf j=0$. This proves
Proposition~\ref{prop:radial-uniqueness}.

\begin{corollary}[Radiative vanishing]\label{cor:radiative-zero}
For every admissible tensor mode with $\Impart\omega>0$, both
phantom-frame radiative tuples vanish:
\begin{equation}\label{eq:full-radiative-zero}
 \psi_2=\psi_1=k=s_{\rm NP}
       =\psi_{-2}=\psi_{-1}=n_{\rm NP}=\ell_{\rm NP}=0.
\end{equation}
\end{corollary}
\begin{proof}
Propositions~\ref{prop:radial-inputs} and~\ref{prop:extension} supply
the distributions and strict transform margin. Radial uniqueness gives zero
on the exterior as $\HH$-valued functions. Continuity in angle gives
pointwise vanishing off the axes. The nonzero radial factors in
\eqref{eq:positive-adjoint-fields}--\eqref{eq:negative-adjoint-fields}
recover $Z_1=Z_2=0$. Lemma~\ref{lem:canonical-pair} then recovers
each four-component tuple. Smooth regular-frame representatives extend
the conclusion to the axes.
\end{proof}

\begin{corollary}[Outgoing radiative mode stability]
\label{cor:outgoing-radiative-zero}
For either spin sign, every solution of the first-order radiative system
with $\Impart\omega>0$ satisfying the outgoing conditions of
Section~\ref{sec:outgoing-radiative} vanishes.
\end{corollary}
\begin{proof}
Proposition~\ref{prop:outgoing-inputs} supplies the horizon factors, weak
angular domain and weighted integrals. Proposition~\ref{prop:extension}
then gives a supported homogeneous pair, including at $\alpha_+=-1$.
Its weight satisfies the strict inequality in
Proposition~\ref{prop:radial-uniqueness} by
\eqref{eq:outgoing-transform-margin}. Thus $v_s=j_s=0$.
The rescaling is invertible for $r>r_+$, and
Lemma~\ref{lem:canonical-pair} recovers the four vanishing radiative
amplitudes on the polar exterior. Their regular horizon and axis
representatives vanish by continuity.
\end{proof}

\section{The nonradiating kernel}\label{sec:kernel}

It remains to identify the tensor perturbations left after
Corollary~\ref{cor:radiative-zero}. The background Maxwell field supplies
a useful geometric object: a normalized chiral two-form whose divergence,
divided by three, is the stationary Killing field. When the radiative
tuples vanish, the variation of this form satisfies the conformal
Killing--Yano equation.
Its divergence then recovers the required infinitesimal coordinate change.
The alignment of the Maxwell field with the stationary geometry also
appears in Wong's characterization of the exact Kerr--Newman solution
\cite{Wong}.

\begin{proposition}[A common gauge vector]\label{prop:common-kernel}
Let $(h,f)$ solve the complex-linearized Einstein--Maxwell equations, with
$\Lie_T(h,f)=\mu(h,f)$, $\mu\ne0$, and
$\Lie_\Phi(h,f)=\ii m(h,f)$. Suppose that the two complete
phantom-frame radiative tuples vanish and that the tensors are smooth at
the axes and locally through the future horizon. Then there is a global
smooth vector $X$, with these same mode and regularity properties, such
that $h=\Lie_Xg$ and $f=\Lie_XF$.
\end{proposition}

\subsection{The Maxwell two-form and its variation}

Choose the orientation for which, in the physical principal orthonormal
coframe, $*e^{01}=-e^{23}$ and $*e^{23}=e^{01}$. Put
\begin{equation}\label{eq:chiral-invariant}
 z_0=r-\ii a\cos\theta=\bar\zeta,\qquad
 \mathcal F=F-\ii *_gF,\qquad I=\mathcal F_{ab}\mathcal F^{ab}.
\end{equation}
The background values are
\begin{equation}\label{eq:chiral-background}
 \mathcal F=-\frac Q{z_0^2}(e^{01}+\ii e^{23}),\qquad
 I_0=-\frac{4Q^2}{z_0^4},\qquad B_0=-\frac{z_0^3}{Q}.
\end{equation}
For a real variation $(g_\varepsilon,F_\varepsilon)$ with derivative
$(h,f)$, define locally near $\varepsilon=0$
\begin{equation}\label{eq:normalized-K}
 K_\varepsilon=B_0
  \exp\!\left[-\tfrac34\log(I_\varepsilon/I_0)\right]\mathcal F_\varepsilon.
\end{equation}
The logarithm is the branch near $1$. Since $I_0$ is nowhere zero,
the first variation is a global expression:
\begin{equation}\label{eq:K-variation}
 \dot K=B_0\left(\dot{\mathcal F}-\frac{3\dot I}{4I_0}\mathcal F\right).
\end{equation}
It extends complex linearly to the perturbations considered here. The
variations $\dot{\mathcal F}$ and $\dot I$, including the metric variation
of the Hodge star, are given in Appendix~\ref{app:CKY}.
All operations are tensorial, and $z_0$ is smooth and nonzero at the
axes and the future horizon.

The background form is the chiral combination of the principal closed
conformal Killing--Yano two-form; see \cite{FrolovKrtousKubiznak}
for its canonical form. In our coordinates it is
\begin{equation}\label{eq:principal-form}
 \begin{aligned}
 K_0&=H_{\rm pr}-\ii *H_{\rm pr},\qquad H_{\rm pr}=\dd b_{\rm pr},\\
 b_{\rm pr}&=-\tfrac12[(r^2+a^2\sin^2\theta)\dd t
                   -a(r^2+a^2)\sin^2\theta\,\dd\phi].
 \end{aligned}
\end{equation}
Its normalization is
\begin{equation}\label{eq:normalized-divergence}
 \frac13\nabla_aK_0^{ab}=T^b.
\end{equation}
For example, $H_{\rm pr}=r e^{01}+a\cos\theta e^{23}$. Using
$\sqrt{|\det g|}=\Sigma\sin\theta$, its raised radial and angular
components give $\nabla_aH_{\rm pr}^{at}=3$ and
$\nabla_aH_{\rm pr}^{a\phi}=0$. Closedness of $H_{\rm pr}$ gives zero
divergence of $*H_{\rm pr}$. The component calculation is recorded in
Appendix~\ref{app:CKY}.

\subsection{The linearized hidden symmetry}

In this subsection an equality ``through first order'' means equality of
the background value and first variation on a spacetime neighborhood.
The metric and field families only realize these derivatives; all field
equations used are their linearized equations.

\begin{lemma}[The CKY equation and Ricci alignment]\label{lem:CKY}
Under the radiative-vanishing hypotheses of
Proposition~\ref{prop:common-kernel}, the form
\eqref{eq:normalized-K} satisfies, through first order,
\begin{align}
 \mathscr D_{abc}
   &:=\nabla_aK_{bc}+\nabla_bK_{ac}
       -2g_{ab}v_c+g_{ac}v_b+g_{bc}v_a=0,
       &v_b&=\tfrac13\nabla^aK_{ab},\label{eq:CKY-defect}\\
 \mathscr O_{ab}
   &:=\Ric_a{}^cK_{bc}+\Ric_b{}^cK_{ac}=0.
       &&\label{eq:Ricci-alignment}
\end{align}
\end{lemma}

\begin{proof}
Use the phantom frame of Section~\ref{sec:reduction}, in the source
signature of Appendix~\ref{app:tensor-identities}. In spinor notation
the two Maxwell factors have, through first order, only middle
components $\varphi$ and $\widetilde \varphi$. The four connection coefficients
corresponding to $k,s_{\rm NP},n_{\rm NP},\ell_{\rm NP}$ vanish.
Here $q=0,1,2,3$ labels the frame directions
$(\ell,n,m_{\rm NP},\bar m_{\rm NP})$, and $D_q$ denotes
differentiation in the corresponding direction.
Writing the unprimed connection matrices as
$\left(\begin{smallmatrix}\mathfrak a_q&\mathfrak b_q\\\mathfrak c_q&-\mathfrak a_q\end{smallmatrix}\right)$,
these are $\mathfrak c_0,\mathfrak c_2,\mathfrak b_1,\mathfrak b_3$.

The Maxwell equations imply
\begin{equation}\label{eq:Maxwell-middle-transport}
 D_q\varphi=-2\varphi\mathfrak v_q,\qquad
 (\mathfrak v_0,\mathfrak v_1,\mathfrak v_2,\mathfrak v_3)
                  =(\mathfrak c_3,\mathfrak b_2,\mathfrak c_1,\mathfrak b_0).
\end{equation}
Here the invariant is $I=-16\varphi^2$. The middle spinor component $k_K$
of the normalized form is proportional to $\varphi^{-1/2}$, so
$D_qk_K=k_K\mathfrak v_q$. These four transport identities and the
four vanishing extreme connection coefficients are precisely the eight
components of
$\nabla_{A'(A}\kappa_{BC)}=0$. Their tensor form is
\eqref{eq:CKY-defect}. Appendix~\ref{app:CKY} gives the contractions
and constants. The corresponding electrovacuum transport identities
appear in Cole and Valiente Kroon \cite{ColeValienteKroon}.

For the second assertion, the Maxwell stress in spinor notation is
proportional to $\phi_{AB}\widetilde\phi_{A'B'}$, while $K$ is
aligned with $\phi_{AB}\epsilon_{A'B'}$. For a symmetric two-spinor
$P$, $P_A{}^CP_{BC}+P_B{}^CP_{AC}=0$. Thus the Maxwell contribution
to \eqref{eq:Ricci-alignment} vanishes algebraically. Its remaining
part is the Einstein--Maxwell residual contracted with $K$, whose
background and first variation vanish. This proves both assertions for
independent complex Maxwell chiralities.
\end{proof}

The passage from an aligned Killing spinor to a Killing vector is described
by Cole and Valiente Kroon \cite{ColeValienteKroon}. To take its first variation we use
the tensor defect identity: for any alternating two-form in dimension four,
with defect as in
\eqref{eq:CKY-defect} and the curvature convention of
Section~\ref{sec:setting}, the curvature commutator gives
\begin{equation}\label{eq:divergence-defect-identity}
 \nabla_av_b+\nabla_bv_a
  =\tfrac12\mathscr O_{ab}-\tfrac12\mathscr Q_{ab}
                +\tfrac1{12}g_{ab}\operatorname{tr}_g\mathscr Q,
 \qquad \mathscr Q_{ab}=\nabla^c\mathscr D_{abc}.
\end{equation}
The derivation in Appendix~\ref{app:CKY} fixes the curvature and
divergence conventions. Lemma~\ref{lem:CKY} therefore gives
$\Lie_{\xi_\varepsilon}g_\varepsilon=0$ through first order, where
$\xi_\varepsilon^b=\tfrac13\nabla_a^{(\varepsilon)}K_\varepsilon^{ab}$.
Define
\begin{equation}\label{eq:Y-definition}
 Y^b=\left.\frac{\dd}{\dd\varepsilon}\right|_0
       \frac13g_\varepsilon^{bj}g_\varepsilon^{aq}
                    \nabla_q^{(\varepsilon)}(K_\varepsilon)_{aj}.
\end{equation}
By \eqref{eq:normalized-divergence}, differentiation yields
\begin{equation}\label{eq:metric-gauge-recovery}
 \Lie_Yg+\Lie_Th=0,\qquad X=-\mu^{-1}Y,\qquad h=\Lie_Xg.
\end{equation}

The tensorial formulas \eqref{eq:K-variation} and \eqref{eq:Y-definition}
define a global smooth vector. Its coordinate expansion, including the
index-raising and connection variations, is \eqref{eq:explicit-Y} in
Appendix~\ref{app:CKY}.
Its background coefficients are stationary and axisymmetric, so this
complex-linear differential construction commutes with $\Lie_T$ and
$\Lie_\Phi$. Hence $[T,X]=\mu X$ and $[\Phi,X]=\ii mX$.
In regular angular and ingoing charts the same formulas have smooth
coefficients and $I_0\ne0$. They give the required local future-horizon
extension and smoothness at the axes.

\subsection{The electromagnetic field for the same vector}

Set $R=f-\Lie_XF$. By covariance,
$D\mathcal E(\Lie_Xg,\Lie_XF)=0$. Hence
\begin{equation}\label{eq:residual-equations}
 \dd R=0,\qquad \dd(*R)=0,\qquad
 R_{ac}F_b{}^c+F_{ac}R_b{}^c-\tfrac12g_{ab}F^{cd}R_{cd}=0.
\end{equation}
Also $\Lie_TR=\mu R$ by the commutator identity for Lie derivatives.

\begin{lemma}[The fixed-metric Maxwell kernel]\label{lem:Maxwell-kernel}
A smooth complex two-form satisfying \eqref{eq:residual-equations}
and $\Lie_TR=\mu R$, $\mu\ne0$, vanishes.
\end{lemma}
\begin{proof}
Let $(\phi,\widetilde\phi)$ be the two background Maxwell spinors
and $(u_R,v_R)$ those of $R$. The zero-stress equation is
\[
 (u_R)_{AB}\widetilde\phi_{A'B'}
                 +\phi_{AB}(v_R)_{A'B'}=0.
\]
Both background factors are nonzero and invertible. Choosing one
nonzero component in each factor shows locally that
$u_R=\gamma\phi$ and $v_R=-\gamma\widetilde\phi$, with $\gamma$
smooth. Subtracting $\gamma$ times the background Maxwell equation
from that for $u_R$ gives
$(\nabla^{AA'}\gamma)\phi_{AB}=0$. Invertibility gives $\dd\gamma=0$.
Thus $R=-\ii\gamma *F$ locally and is stationary. Its nonzero
temporal frequency forces $R=0$.
\end{proof}

Applying this lemma gives $f=\Lie_XF$ for the vector already constructed,
and proves Proposition~\ref{prop:common-kernel}.

\begin{proof}[Proof of Theorem~\ref{thm:main}]
The tensor reduction and boundary estimates supply the radial pairs.
Corollary~\ref{cor:radiative-zero} makes both radiative tuples zero.
Proposition~\ref{prop:common-kernel} then constructs
$X\in\mathcal X_{a,Q,m,\omega}$ generating $(h,f)$.
\end{proof}

The explicit gauge construction also preserves the decay at infinity.

\begin{lemma}[Decay of the gauge vector]\label{lem:gauge-decay}
Let $(h,f)\in\mathcal S_{a,Q,m,\omega}$ satisfy
\eqref{eq:tensor-decay} with rate $\eta>0$. The common gauge vector
$X=-\mu^{-1}Y$ constructed above satisfies, at $t=0$,
\begin{equation}\label{eq:gauge-vector-decay}
 |\partial_{t,x,y,z}^{\alpha}X^a|
       \le C_\alpha(1+r)^N e^{-\eta r},\qquad
 |\alpha|\le1,\quad r\ge R,
\end{equation}
uniformly in angle, for suitable $N\ge0$ and $R>r_+$. In particular,
for every $0<\eta'<\eta$ these components are bounded by
$C'_{\alpha,\eta'}e^{-\eta'r}$.
\end{lemma}

\begin{proof}
The variation \eqref{eq:K-variation} is algebraic in $h,f$.
Taking its divergence in \eqref{eq:Y-definition}, including the
connection and index-raising variations, therefore expresses $X$ as a
first-order linear differential operator in the two tensors.
In the asymptotic Cartesian coordinates, its coefficients and their
first spatial derivatives have polynomial bounds. These bounds follow
from the explicit background factors and are detailed in
Appendix~\ref{app:CKY-gauge-bounds}.
The mode equations replace all time derivatives by powers of $\mu$, so
\begin{equation}\label{eq:gauge-vector-jet-bound}
 |X|+|\partial_{x,y,z}X|
   \le C(1+r)^N\sum_{|\alpha|\le2}
       \bigl(|\partial_{x,y,z}^\alpha h|
                         +|\partial_{x,y,z}^\alpha f|\bigr).
\end{equation}
Applying \eqref{eq:tensor-decay} gives the spatial estimates in
\eqref{eq:gauge-vector-decay}; the modal relation
$\partial_tX=\mu X$ gives the time derivative.
Finally, $(1+r)^N e^{-(\eta-\eta')r}$ is bounded for $r\ge R$,
which proves the last assertion.
\end{proof}

\section{Physical interpretation and further questions}\label{sec:discussion}

The theorem rules out a coupled gravitational--electromagnetic
exponentially growing tensor mode in the specified future-regular,
exponentially decaying class, modulo a common infinitesimal coordinate
change. Rotation and electric charge enter exactly. The mechanism is
particularly transparent in \eqref{eq:positive-contradiction}: the
quadratic form $E_1$ of the coefficient linear in $\omega$ is real, so its contribution
vanishes after multiplication by $\bar\omega$ and taking imaginary parts.
The angular inequalities and the radial coefficient
\eqref{eq:W-positive} supply positive forms. This positivity belongs
to the transformed system and is compatible with superradiant energy
exchange in the physical exterior \cite{BritoCardosoPani}.

At nonzero frequency the charge variations vanish directly. If
$q_*=*f+(\dot *_h)F$, the Maxwell equations give $\dd f=\dd q_*=0$
and both forms have temporal weight $\mu$. Cartan's formula gives
\begin{equation}\label{eq:flux-potentials}
 f=\dd(\mu^{-1}\iota_Tf),\qquad
 q_*=\dd(\mu^{-1}\iota_Tq_*).
\end{equation}
Their fluxes through closed two-surfaces are therefore zero. The
nonradiating conclusion is stronger: the metric and Maxwell field
are generated by the same global vector.

The next evolution question is quantitative. A sourced version of the
transform estimates, with frequency control and reconstruction bounds,
would connect this mode calculation to boundedness and decay for general
initial data. He's linear evolution result \cite{He} provides such a
conclusion in the weak-charge, slow-rotation regime. In the uncharged Kerr
case, Shlapentokh-Rothman and Teixeira da Costa combine uniform frequency
estimates with physical-space analysis to obtain boundedness and decay
for the spin-$\pm1$ and spin-$\pm2$ Teukolsky fields throughout the
subextremal range \cite{ShlapentokhTeixeiraFrequency,ShlapentokhTeixeiraPhysical}.
Extending He's Kerr--Newman evolution result \cite{He}
through the full coupled parameter range requires estimates
adapted to the low-frequency kernel and the radiative boundary spaces.

There are also two natural limiting questions. As the background tends
to extremality, the exponential rate
$\beta\sqrt{M^2-a^2-Q^2}$ in \eqref{eq:infinite-endpoint} degenerates.
A limit of the present argument would require a different control of
that endpoint. As $Q\to0$, both the angular normalization $c_0$ and
the Maxwell construction of $K$ are singular; suitable rescaled
variables could relate the two coupled branches to the gravitational
and electromagnetic Kerr equations, as in the separated analysis of
Destounis, Cardoso and Hintz \cite{DestounisCardosoHintz}.

\appendix
\section{Tensor identities for the radiative reduction}\label{app:tensor-identities}

This appendix gives the contractions used in
Proposition~\ref{prop:tensor-radiative}. All frame quantities use
\eqref{eq:source-signature} and the ordered frame
$(e_1,e_2,e_3,e_4)=(\ell,n,m_{\rm NP},\bar m_{\rm NP})$.
The curvature convention is
$R(X,Y)=[\nabla_X,\nabla_Y]-\nabla_{[X,Y]}$.
The source contractions are
\begin{gather}
 \Psi_0=-C_{1313},\quad \Psi_1=-C_{1213},\quad
 \Psi_2=-C_{1342},\quad \Psi_3=-C_{1242},\quad \Psi_4=-C_{2424},
 \label{eq:weyl-contractions}\\
 \Phi_0=F_{13},\qquad \Phi_1=\tfrac12(F_{12}+F_{43}),\qquad
 \Phi_2=F_{42}.
 \label{eq:maxwell-contractions}
\end{gather}
The frame connection convention is
$\gamma_{ijk}=\widehat g(\nabla_{e_k}e_i,e_j)$, with
$\kappa_{\rm NP}=-\gamma_{311}$,
$\sigma_{\rm NP}=-\gamma_{313}$,
$\lambda_{\rm NP}=\gamma_{424}$ and
$\nu_{\rm NP}=\gamma_{422}$.

\subsection{Background coefficients and the eight identities}

The background coefficients needed in the contractions are
\begin{gather}
 \Psi_2=\frac{Q^2-M\zeta}{\zeta\bar\zeta^3},\qquad
 \rho=-\frac1{\bar\zeta},\qquad
 \pi=\frac{\ii a\sin\theta}{\sqrt2\bar\zeta^2},\qquad
 \alpha=\pi-\frac{\cot\theta}{2\sqrt2\bar\zeta},
 \label{eq:np-background-one}\\
 \beta_{\rm NP}=\frac{\cot\theta}{2\sqrt2\zeta},\qquad
 \tau=-\frac{\ii a\sin\theta}{\sqrt2\Sigma},\qquad
 \mu_{\rm NP}=-\frac{\Delta}{2\zeta\bar\zeta^2},\qquad
 \gamma=\mu_{\rm NP}+\frac{r-M}{2\Sigma},
 \label{eq:np-background-two}\\
 \widetilde\rho=-\frac1\zeta,\qquad
 \widetilde\beta_{\rm NP}=\frac{\cot\theta}{2\sqrt2\bar\zeta},\qquad
 \widetilde\tau=\frac{\ii a\sin\theta}{\sqrt2\Sigma}.
 \label{eq:np-background-three}
\end{gather}
A tilde denotes the other spinor chirality. Superscript $(1)$ below denotes
a first variation in the phantom frame; unmarked coefficients are background
values. Put $\mathfrak f=\Phi_1\widetilde\Phi_1$. The four contracted
Bianchi equations are
\begin{align}
 (\overline{\boldsymbol\delta}-4\alpha+\pi)\Psi_0^{(1)}
 -(\mathbf D-4\rho)\Psi_1^{(1)}
   &=(3\Psi_2-4\mathfrak f)\kappa_{\rm NP}^{(1)},\label{eq:raw-A-plus}\\
 (\mathbf N-4\gamma+\mu_{\rm NP})\Psi_0^{(1)}
 -(\boldsymbol\delta-4\tau-2\beta_{\rm NP})\Psi_1^{(1)}
   &=(3\Psi_2+4\mathfrak f)\sigma_{\rm NP}^{(1)},\label{eq:raw-B-plus}\\
 (\boldsymbol\delta+4\beta_{\rm NP}-\tau)\Psi_4^{(1)}
 -(\mathbf N+4\mu_{\rm NP}+2\gamma)\Psi_3^{(1)}
   &=(-3\Psi_2+4\mathfrak f)\nu_{\rm NP}^{(1)},\label{eq:raw-A-minus}\\
 (\mathbf D-\rho)\Psi_4^{(1)}
 -(\overline{\boldsymbol\delta}+4\pi+2\alpha)\Psi_3^{(1)}
   &=-(3\Psi_2+4\mathfrak f)\lambda_{\rm NP}^{(1)}.\label{eq:raw-B-minus}
\end{align}
The curvature and Maxwell commutator equations are
\begin{align}
 (\mathbf D-\rho-\widetilde\rho)\sigma_{\rm NP}^{(1)}
 -(\boldsymbol\delta-\tau-2\beta_{\rm NP})\kappa_{\rm NP}^{(1)}
   &=\Psi_0^{(1)},\label{eq:raw-C-plus}\\
 (\mathbf N-\mu_{\rm NP}-4\gamma)\kappa_{\rm NP}^{(1)}
 -(\overline{\boldsymbol\delta}-4\alpha-\pi-\widetilde\tau)\sigma_{\rm NP}^{(1)}
   &=-2\Psi_1^{(1)},\label{eq:raw-D-plus}\\
 (\mathbf N+2\gamma+2\mu_{\rm NP})\lambda_{\rm NP}^{(1)}
 -(\overline{\boldsymbol\delta}+4\alpha+2\widetilde\beta_{\rm NP}
            -\widetilde\tau)\nu_{\rm NP}^{(1)}
   &=-\Psi_4^{(1)},\label{eq:raw-C-minus}\\
 (\mathbf D+2\rho-\widetilde\rho)\nu_{\rm NP}^{(1)}
 -(\boldsymbol\delta+4\beta_{\rm NP}+2\tau)\lambda_{\rm NP}^{(1)}
   &=2\Psi_3^{(1)}.\label{eq:raw-D-minus}
\end{align}
The operators on modal amplitudes are
\eqref{eq:radial-frame-derivatives}--\eqref{eq:angular-frame-derivatives}.

\subsection{The tensor contractions}

Identify frame labels $1,2,3,4$ with spinor pairs
$(00),(11),(01),(10)$ and set $\epsilon_{01}=1$. Write the two independent
trace-free spin connections as
\begin{equation}\label{eq:spin-connections}
 A_k=\begin{pmatrix}a_k&b_k\\c_k&-a_k\end{pmatrix},\qquad
 \widetilde A_k=\begin{pmatrix}\widetilde a_k&\widetilde b_k\\
                             \widetilde c_k&-\widetilde a_k\end{pmatrix}.
\end{equation}
The vector connection is $A_k\otimes I+I\otimes\widetilde A_k$, and
\begin{align}
 C_{AA'BB'CC'DD'}&=-\Psi_{ABCD}\epsilon_{A'B'}\epsilon_{C'D'}
                 -\widetilde\Psi_{A'B'C'D'}\epsilon_{AB}\epsilon_{CD},
                 \label{eq:weyl-spinor-decomposition}\\
 F_{AA'BB'}&=\phi_{AB}\epsilon_{A'B'}
                         +\widetilde\phi_{A'B'}\epsilon_{AB}.
                 \label{eq:maxwell-spinor-decomposition}
\end{align}
In the phantom frame the Einstein--Maxwell equation gives, through first
order,
\begin{equation}\label{eq:aligned-ricci}
 \Ric_{12}=\Ric_{34}=4\Phi_1\widetilde\Phi_1,\qquad R=0,
\end{equation}
with the other Ricci entries zero. Expanding
\begin{equation}\label{eq:contracted-bianchi}
 \nabla^aC_{abcd}
       =\tfrac12(\nabla_c\Ric_{bd}-\nabla_d\Ric_{bc})
\end{equation}
using \eqref{eq:spin-connections}--\eqref{eq:aligned-ricci}, and taking its
first variation for $(b,c,d)$ equal to $(1,1,3)$, $(3,1,3)$, $(2,2,4)$,
and $(4,2,4)$, gives
\eqref{eq:raw-A-plus}--\eqref{eq:raw-B-minus}. Variations of middle
components multiply background-zero extreme connection coefficients in
these contractions.

For the companion equations the connection entries are
\begin{equation}\label{eq:spin-connection-slots}
 \begin{aligned}
 (c_\ell,c_n,c_m,c_{\bar m})&=(-\kappa_{\rm NP},-\tau,-\sigma_{\rm NP},-\rho),\\
 (b_\ell,b_n,b_m,b_{\bar m})&=(\pi,\nu_{\rm NP},\mu_{\rm NP},\lambda_{\rm NP}).
 \end{aligned}
\end{equation}
If $C_{kl}{}^v$ are the frame commutator coefficients, their curvature is
\begin{equation}\label{eq:spin-curvature}
 \mathcal R_{kl}=e_k(A_l)-e_l(A_k)+[A_k,A_l]-C_{kl}{}^vA_v.
\end{equation}
The components $R_{1313}=-\Psi_0$ and $R_{2424}=-\Psi_4$ give
\eqref{eq:raw-C-plus} and \eqref{eq:raw-C-minus}.

\subsection{The two Maxwell commutator equations}

The remaining two equations combine curvature with the closedness of the
Maxwell logarithmic derivative. We use the perturbed frame in the algebra
below and take the first variation at the end. All field identities are
understood through first order. The required curvature components are
\begin{equation}\label{eq:paired-curvature-components}
 R_{1321}=\Psi_1,\quad R_{1343}=-\Psi_1,\qquad
 R_{2412}=\Psi_3,\quad R_{2434}=-\Psi_3,
\end{equation}
together with the source-free Maxwell relation, locally written with
$u_{\rm M}=\log\Phi_1$,
\begin{equation}\label{eq:maxwell-log-identity}
 (\mathbf Du_{\rm M},\mathbf Nu_{\rm M},
   \boldsymbol\delta u_{\rm M},\overline{\boldsymbol\delta}u_{\rm M})
       =-2(c_{\bar m},b_m,c_n,b_\ell).
\end{equation}
Dividing the four tensor Maxwell contractions
\eqref{eq:Maxwell-contractions} by the nonzero middle component
$\varphi=\Phi_1$ gives this logarithmic form.
Only the differential of the local logarithm enters. Put
$\vartheta_v=(c_{\bar m},b_m,c_n,b_\ell)_v$, with frame indices ordered as
$(\ell,n,m,\bar m)$. Applying the two scalar commutators to
\eqref{eq:maxwell-log-identity} gives
\begin{align}
 \mathbf Dc_n-\boldsymbol\delta c_{\bar m}
    &=C_{\ell m}{}^v\vartheta_v,\label{eq:Maxwell-commutator-positive}\\
 \mathbf Nb_\ell-\overline{\boldsymbol\delta}b_m
    &=C_{n\bar m}{}^v\vartheta_v.\label{eq:Maxwell-commutator-negative}
\end{align}
These identities remove derivatives of the middle connection coefficients
from the curvature equations.

To display the cancellation, write
$\mathbf C_{kl}=(C_{kl}{}^\ell,C_{kl}{}^n,C_{kl}{}^m,C_{kl}{}^{\bar m})$.
Torsion-freeness and the tensor-product connection give
$C_{kl}{}^v=\Gamma_k{}^v{}_l-\Gamma_l{}^v{}_k$, hence
\begin{align}
 \mathbf C_{\ell m}
  &=(-a_m-\widetilde a_m+\widetilde b_\ell,\ c_\ell,
       \ a_\ell-\widetilde a_\ell-\widetilde c_m,\ -c_m),
       \label{eq:commutator-row-lm}\\
 \mathbf C_{n\bar m}
  &=(b_n,\ a_{\bar m}+\widetilde a_{\bar m}+\widetilde c_n,
       \ -b_{\bar m},\ -a_n+\widetilde a_n-\widetilde b_{\bar m}),
       \label{eq:commutator-row-nmb}\\
 \mathbf C_{n\ell}
  &=(a_n+\widetilde a_n,\ a_\ell+\widetilde a_\ell,
       \ -b_\ell+\widetilde c_n,\ -\widetilde b_\ell+c_n),
       \label{eq:commutator-row-nl}\\
 \mathbf C_{\bar m m}
  &=(-b_m+\widetilde b_{\bar m},\ c_{\bar m}-\widetilde c_m,
       \ a_{\bar m}-\widetilde a_{\bar m},\ a_m-\widetilde a_m).
       \label{eq:commutator-row-mbm}
\end{align}
For the algebraic part of the curvature set
\[
 \mathcal Q_{kl}=[A_k,A_l]-C_{kl}{}^vA_v.
\]
Its off-diagonal entries are
\begin{align}
 (\mathcal Q_{kl})_{21}
    &=2(c_ka_l-a_kc_l)-C_{kl}{}^vc_v,
         \label{eq:curvature-algebraic-21}\\
 (\mathcal Q_{kl})_{12}
    &=2(a_kb_l-b_ka_l)-C_{kl}{}^vb_v.
         \label{eq:curvature-algebraic-12}
\end{align}

The paired components in \eqref{eq:paired-curvature-components} read
\begin{equation}\label{eq:paired-spin-curvatures}
 (\mathcal R_{n\ell})_{21}-(\mathcal R_{\bar m m})_{21}=2\Psi_1,
 \qquad
 (\mathcal R_{\ell n})_{12}-(\mathcal R_{m\bar m})_{12}=2\Psi_3.
\end{equation}
Expanding their derivative terms by \eqref{eq:spin-curvature}, and using
\eqref{eq:Maxwell-commutator-positive} and
\eqref{eq:Maxwell-commutator-negative}, gives
\begin{align}
 \mathbf Nc_\ell-\overline{\boldsymbol\delta}c_m+\mathfrak A_+
      &=2\Psi_1,\label{eq:connection-companion-positive}\\
 \mathbf Db_n-\boldsymbol\delta b_{\bar m}+\mathfrak A_-
      &=2\Psi_3,\label{eq:connection-companion-negative}
\end{align}
where
\begin{align}
 \mathfrak A_+
   &=-C_{\ell m}{}^v\vartheta_v
          +(\mathcal Q_{n\ell})_{21}-(\mathcal Q_{\bar m m})_{21},
          \label{eq:companion-algebraic-positive}\\
 \mathfrak A_-
   &=-C_{n\bar m}{}^v\vartheta_v
          +(\mathcal Q_{\ell n})_{12}-(\mathcal Q_{m\bar m})_{12}.
          \label{eq:companion-algebraic-negative}
\end{align}
Substitution of the four commutator rows and the two off-diagonal entries
collects these expressions into
\begin{align}
 \mathfrak A_+
   &=c_\ell(-3a_n-\widetilde a_n-2b_m+\widetilde b_{\bar m})
     +c_m(3a_{\bar m}-\widetilde a_{\bar m}+2b_\ell-\widetilde c_n),
       \label{eq:companion-factorization-positive}\\
 \mathfrak A_-
   &=b_n(3a_\ell+\widetilde a_\ell-2c_{\bar m}+\widetilde c_m)
     +b_{\bar m}(-3a_m+\widetilde a_m-\widetilde b_\ell+2c_n).
       \label{eq:companion-factorization-negative}
\end{align}
Thus every remaining term contains one of
$c_\ell,c_m,b_n,b_{\bar m}$, all zero on the background.

The Kinnersley background connection satisfies
\begin{gather}
 a_\ell=\widetilde a_\ell=0,\qquad
 (a_n,a_m,a_{\bar m})=(\gamma,\beta_{\rm NP},\alpha),
       \label{eq:background-spin-diagonals}\\
 \widetilde a_n-\widetilde b_{\bar m}=\gamma-\mu_{\rm NP},\qquad
 b_\ell-\widetilde a_{\bar m}=\alpha,\qquad
 \widetilde a_m-\widetilde b_\ell=-\beta_{\rm NP},
       \label{eq:background-spin-relations}\\
 \widetilde c_n=-\widetilde\tau,\qquad
 \widetilde c_m=-\widetilde\rho.
       \label{eq:background-primed-offdiagonals}
\end{gather}
For example, the middle relation in
\eqref{eq:background-spin-relations} is
$\pi-\widetilde\beta_{\rm NP}=\alpha$. The other relations use
$\gamma-\mu_{\rm NP}=(r-M)/(2\Sigma)$ and the primed counterparts of
\eqref{eq:np-background-one}--\eqref{eq:np-background-three}.
Since the four extreme coefficients vanish, varying
\eqref{eq:companion-factorization-positive}--\eqref{eq:companion-factorization-negative}
uses only these background values:
\begin{align}
 \mathfrak A_+^{(1)}
   &=-(4\gamma+\mu_{\rm NP})c_\ell^{(1)}
       +(4\alpha+\pi+\widetilde\tau)c_m^{(1)},
       \label{eq:companion-first-positive}\\
 \mathfrak A_-^{(1)}
   &=(2\rho-\widetilde\rho)b_n^{(1)}
       -(4\beta_{\rm NP}+2\tau)b_{\bar m}^{(1)}.
       \label{eq:companion-first-negative}
\end{align}
In particular, variations of the middle coefficients multiply zero
background factors and disappear. Frame variations in the four derivative
terms likewise act on identically zero background scalars. Using
\eqref{eq:spin-connection-slots} in
\eqref{eq:connection-companion-positive}--\eqref{eq:connection-companion-negative}
now gives
\begin{align}
 (\mathbf N-\mu_{\rm NP}-4\gamma)\kappa_{\rm NP}^{(1)}
   -(\overline{\boldsymbol\delta}-4\alpha-\pi-\widetilde\tau)
                       \sigma_{\rm NP}^{(1)}&=-2\Psi_1^{(1)},
                        \label{eq:derived-Maxwell-positive}\\
 (\mathbf D+2\rho-\widetilde\rho)\nu_{\rm NP}^{(1)}
   -(\boldsymbol\delta+4\beta_{\rm NP}+2\tau)
                       \lambda_{\rm NP}^{(1)}&=2\Psi_3^{(1)}.
                        \label{eq:derived-Maxwell-negative}
\end{align}
These are \eqref{eq:raw-D-plus} and \eqref{eq:raw-D-minus}.

\subsection{Rescaling to the radiative variables}

The background identities
\begin{equation}\label{eq:source-coupling-factors}
 \begin{gathered}
 3\Psi_2-4\mathfrak f=-\frac{F_+}{\bar\zeta^3},\qquad
 3\Psi_2+4\mathfrak f=-\frac{F_-}{\bar\zeta^3},\\
 F_\pm=3\left(M-\frac{Q^2}{\zeta}\right)
                         \pm\frac{Q^2\bar\zeta}{\zeta^2}
 \end{gathered}
\end{equation}
and the rescalings \eqref{eq:radiative-weyl}--\eqref{eq:radiative-connection}
convert the eight equations into Hintz's systems. For example,
\eqref{eq:raw-A-plus} becomes
\begin{equation}\label{eq:rescaled-example}
 \left(\mathcal L_2-\frac{3\ii a\sin\theta}{\bar\zeta}\right)\psi_2
 -\left(\mathcal D_0+\frac3{\bar\zeta}\right)\psi_1=-2kF_+,
\end{equation}
where $\mathcal D_j=\partial_r+\ii K/\Delta+j\Delta'/\Delta$ and
$\mathcal L_j=\partial_\theta+\widehat Q+j\cot\theta$.
The factors $F_\pm$ remain as multiplicative coefficients in the first-order
equations. The matrix transformation is invertible by
\eqref{eq:integrating-matrix} throughout the polar exterior.

\section{Regular-frame estimates at the radial endpoints}\label{app:boundary-details}

\subsection{Frame weights and a common horizon collar}

For a diagonal frame change $e_i\mapsto d_ie_i$ one has
\begin{equation}\label{eq:frame-weight-rule}
 \widehat g(\nabla_{d_ke_k}(d_ie_i),d_je_j)
 =d_kd_id_j\widehat g(\nabla_{e_k}e_i,e_j)
       +d_kd_j e_k(d_i)\widehat g(e_i,e_j).
\end{equation}
For each of $\kappa_{\rm NP},\sigma_{\rm NP},\nu_{\rm NP},\lambda_{\rm NP}$,
the last Gram entry is zero. Its first variation is also zero by
\eqref{eq:frame-variation}. Thus derivatives of the boost and regularizing
spin phase drop out of these connection projections. The raw weights are
\begin{equation}\label{eq:raw-frame-weights}
 \begin{array}{c|rrrrrrrr}
  &\delta\Psi_0&\delta\Psi_1&\delta\kappa_{\rm NP}&\delta\sigma_{\rm NP}
  &\delta\Psi_4&\delta\Psi_3&\delta\nu_{\rm NP}&\delta\lambda_{\rm NP}\\\hline
  \text{boost}&2&1&2&1&-2&-1&-2&-1\\
  \text{spin}&2&1&1&2&-2&-1&-1&-2
 \end{array}.
\end{equation}
Near the north and south axes, respectively, a spin-weight $q$ component
has a regular representative after multiplication by
$e^{\ii q\widetilde\phi}$ and $e^{-\ii q\widetilde\phi}$.

Choose the meridian $v=\widetilde\phi=0$. In Boyer--Lindquist coordinates
it is $(t,\phi)=(-r_*,-\phi_*)$, so its modal factor is $H^{-1}$.
If $\mathbf u_\pm$ are the raw polar amplitudes in the orders of the
table and $u_\pm$ their ingoing-frame meridian values, the weight rule gives
\begin{equation}\label{eq:raw-horizon-transport}
 \begin{pmatrix}\mathbf u_+\\\mathbf u_-\end{pmatrix}
 =H\operatorname{diag}(\Delta^{-2},\Delta^{-1},\Delta^{-2},\Delta^{-1},
                      \Delta^2,\Delta,\Delta^2,\Delta)
       \begin{pmatrix}u_+\\u_-\end{pmatrix}.
\end{equation}
All tensor and frame transformations are performed before restriction to
this meridian.

At each point of the horizon sphere, the tensor hypothesis supplies a
smooth extension on a four-dimensional neighborhood. The regular frame
normalization and phantom adjustment on that neighborhood give smooth
meridian values near $(\varrho,\theta)=(0,\theta_0)$. A finite angular
cover and a partition of unity give a common collar
$|\varrho|<\epsilon$ with smooth meridian representatives for
$0\le\theta\le\pi$. The positive-side values already agree on overlaps,
so this gluing preserves the exterior fields. It uses the tensor extensions
at the chosen finite advanced time.

\subsection{Cancellation of the half powers}

The matrices in \eqref{eq:integrating-matrix-split} are
\begin{equation}\label{eq:smooth-integrating-matrices}
 \mathsf X_1=\operatorname{diag}(Q/\bar\zeta,Q/\zeta),\qquad
 \mathsf X_2=
 \begin{pmatrix}
 -Qa\sin\theta/\bar\zeta&\ii(M-Q^2/\zeta)\\
 -\ii(M-Q^2/\bar\zeta)&Qa\sin\theta/\zeta
 \end{pmatrix}.
\end{equation}
Introduce the constant maps
\begin{equation}\label{eq:sector-coordinate-maps}
 \mathsf C u=\frac1{\sqrt2}
      \begin{pmatrix}u_1+\ii u_2\\u_1-\ii u_2\end{pmatrix},\qquad
 \mathsf D u=\frac1{\sqrt2}
      \begin{pmatrix}\ii(u_1+\ii u_2)\\-\ii(u_1-\ii u_2)\end{pmatrix}.
\end{equation}
For the smooth raw inputs $u_\pm=(u_{0,\pm},u_{1,\pm},u_{2,\pm},u_{3,\pm})$
in \eqref{eq:raw-horizon-transport}, set
\begin{align}
 E_+&=\begin{pmatrix}u_{0,+}\\-2Q u_{2,+}/(\sqrt2\bar\zeta^2)\end{pmatrix},&
 O_+&=\begin{pmatrix}\sqrt2\bar\zeta u_{1,+}\\
                         -2Q\zeta u_{3,+}/\bar\zeta^2\end{pmatrix},
                         \label{eq:smooth-positive-slots}\\
 E_-&=\begin{pmatrix}\bar\zeta^4u_{0,-}\\
                          2Q\zeta\bar\zeta u_{2,-}/\sqrt2\end{pmatrix},&
 O_-&=\begin{pmatrix}\bar\zeta^3u_{1,-}/\sqrt2\\Q\bar\zeta u_{3,-}\end{pmatrix}.
                         \label{eq:smooth-negative-slots}
\end{align}
With $d_\Delta=\sqrt\Delta$, the fields
\eqref{eq:y-positive}--\eqref{eq:y-negative} become
\begin{align}
 y_\pm^{(+)}&=H\Delta^{-3/4}\sqrt{\sin\theta}
                          (E_+\pm\ii d_\Delta O_+),
                          \label{eq:y-positive-horizon}\\
 y_\pm^{(-)}&=H\Delta^{3/4}\sqrt{\sin\theta}
                          (d_\Delta E_-\mp\ii O_-).
                          \label{eq:y-negative-horizon}
\end{align}
Substitution into \eqref{eq:transformed-four-field} and
\eqref{eq:canonical-fields} gives
\begin{align}
 Z_1^{(+)}&=H\Delta^{-1/4}\sqrt{\sin\theta}\,
                    \mathsf C(\mathsf X_1E_++\ii\mathsf X_2O_+),
                    \label{eq:explicit-Z1-positive}\\
 Z_2^{(+)}&=H\Delta^{-3/4}\sqrt{\sin\theta}\,
                    \mathsf D(\mathsf X_2E_++\ii\Delta\mathsf X_1O_+),
                    \label{eq:explicit-Z2-positive}\\
 Z_1^{(-)}&=H\Delta^{3/4}\sqrt{\sin\theta}\,
                    \mathsf C(\Delta\mathsf X_1E_--\ii\mathsf X_2O_-),
                    \label{eq:explicit-Z1-negative}\\
 Z_2^{(-)}&=H\Delta^{5/4}\sqrt{\sin\theta}\,
                    \mathsf D(\mathsf X_2E_--\ii\mathsf X_1O_-).
                    \label{eq:explicit-Z2-negative}
\end{align}
Each expression inside the constant maps is smooth through $r=r_+$ and at
both angular endpoints. These formulas give the four exponents in
\eqref{eq:canonical-horizon-factors}.

\subsection{Hilbert smoothness and extension}

If $g(\varrho,\theta)$ is smooth on the angular collar, then
\begin{equation}\label{eq:hilbert-collar-map}
 \varrho\longmapsto[\sqrt{\sin\theta}\,g(\varrho,\theta)]\in\HH
\end{equation}
is smooth in Hilbert norm. On a compact radial subinterval all radial
derivatives of $g$ are uniformly bounded in $\theta$. Taylor's formula with
uniform remainder, integrated against $\sin\theta\,\dd\theta$, shows that
the $k$th derivative of \eqref{eq:hilbert-collar-map} is represented by
$\sqrt{\sin\theta}\,\partial_{\varrho}^kg$. The same argument applies on
each compact positive radial interval. Agreement of the representatives
identifies these derivatives with the canonical pointwise derivatives.

For the rescaled fields, put $\gamma_s=(1+3s)/2$ and use the index assignments
$\iota_v(+)=2$, $\iota_j(+)=1$, $\iota_v(-)=1$, $\iota_j(-)=2$.
Near zero their normalized amplitudes are
\begin{align}
 V_s(\varrho)&=(\delta+\varrho)^{-\gamma_s}
       H_0(\varrho)^2e^{-\ii c\omega(r_++\varrho)}
       F_{\iota_v(s),s}(\varrho),\label{eq:normalized-adjoint-v}\\
 J_s(\varrho)&=(\delta+\varrho)^{1-\gamma_s}
       H_0(\varrho)^2e^{-\ii c\omega(r_++\varrho)}
       F_{\iota_j(s),s}(\varrho).\label{eq:normalized-adjoint-j}
\end{align}

The collar and the positive-side curve agree where both are defined. Glue
them there, continue the collar a short distance to negative $\varrho$, and
cut it off before the negative end of the collar. Extending by zero farther
to the left produces a smooth $\HH$-valued amplitude on $\mathbb R$ that
preserves every positive-side value. This proves the extension assertion
for $F_{k,s}$ and, after extracting the smooth factors in
\eqref{eq:normalized-adjoint-v}--\eqref{eq:normalized-adjoint-j}, for $V_s,J_s$.

\subsection{Polynomial coefficient bounds at infinity}

Choose closed smaller regular angular caps covering the sphere. The tensor
transition maps and their finitely many derivatives have polynomial radial
bounds on these caps. In a stationary chart, the mode equations give
$\partial_t h=\mu h$ and $\partial_t f=\mu f$ in components. Commutation
of local derivatives then gives, for example,
$\partial_i\partial_t h=\mu\partial_i h$ and
$\partial_t^2h=\mu^2h$. Thus the spatial estimates
\eqref{eq:tensor-decay} control the full derivatives required in
Proposition~\ref{prop:tensor-radiative}.

In the regular frames each radiative quantity is a finite sum of the form
\begin{equation}\label{eq:finite-jet-infinity}
 \mathcal R(h,f)=\sum_{|\alpha|\le2}a_\alpha(r,\Omega)\partial^\alpha h
              +\sum_{|\alpha|\le1}b_\alpha(r,\Omega)\partial^\alpha f.
\end{equation}
The coefficient functions include the background connection and curvature,
the frame and its variation, and the nonzero middle Maxwell inverses.
After factoring out powers of $r$, these coefficients are smooth in
$x=1/r$ near $x=0$ on each compact cap. In particular,
$\Delta/r^2$ stays bounded above and away from zero, while
$|\zeta|,|\bar\zeta|\ge r$. Each coefficient in
\eqref{eq:finite-jet-infinity} is therefore bounded by some $Cr^N$,
uniformly on the cap.

The return to polar components uses spin phases of modulus one and
polynomially bounded boosts. Differentiated spin phases have zero
projection in the extreme connection entries by
\eqref{eq:frame-weight-rule}. Hence the finite cover gives a single bound
for all polar angles. The rescalings, integrating matrices and fixed
projectors also have polynomial bounds. Applying them to
\eqref{eq:finite-jet-infinity} proves the pointwise estimate used in
\eqref{eq:canonical-infinity}. This argument estimates the field values at
infinity; radial smoothness follows separately from the local construction.

\section{The angular domain and the zero-frequency basis}\label{app:angular}

\subsection{The compact core at the poles}

Put $n=sm$ and $W_n=\tfrac32\cot\theta+n\csc\theta$. In the
$\sigma_1$ eigenbasis the massless expression is
$D_0(f,g)=(\ii q_-g,\ii q_+f)$, with $q_\pm=\partial_\theta\pm W_n$.
At either endpoint, using its distance $t$ as coordinate, each scalar
factor is, up to sign,
\begin{equation}\label{eq:singular-factor}
 q_\gamma=\partial_t+\gamma/t+b_0(t),\qquad
 |\gamma|\ge\tfrac12,\qquad b_0(t)=O(t).
\end{equation}
The four pole coefficients are $n+3/2,-n-3/2,3/2-n,n-3/2$.
If $u,q_\gamma u=g\in L^2$, the weak equation gives local absolute
continuity away from zero. An integrating factor
$\vartheta=t^\gamma\exp\int_0^t b_0(\tau)\,\dd\tau$ gives
$(\vartheta u)'=\vartheta g$.

For $\gamma\ge1/2$, $\vartheta u$ has a limit at zero, and its
$L^2$ condition makes that limit zero. Thus
$u(t)=\vartheta(t)^{-1}\int_0^t\vartheta(\tau)g(\tau)\,\dd\tau
=o(\sqrt t)$. For $\gamma<-1/2$, integration from a fixed positive
point, followed by splitting at a small fixed distance, gives the same
rate. At $\gamma=-1/2$, the corresponding estimate is
\begin{equation}\label{eq:critical-rate}
 |u(t)|=o\bigl(\sqrt{t\log(1/t)}\bigr).
\end{equation}

Take $\psi\in C^\infty(\mathbb R;[0,1])$ with $\psi=0$ on
$(-\infty,0]$ and $\psi=1$ on $[1,\infty)$, and put
$\chi_L(t)=\psi((\log t+2L)/L)$ for $t>0$. Its derivative is
supported on $[e^{-2L},e^{-L}]$ and bounded by $C/(Lt)$.
By \eqref{eq:critical-rate},
\[
 \|\chi_L'u\|_{L^2}^2
 \le \frac{C\varepsilon_L}{L^2}
      \int_{e^{-2L}}^{e^{-L}}\frac{\log(1/t)}t\,\dd t
 \le C'\varepsilon_L\longrightarrow0.
\]
Dominated convergence handles $(1-\chi_L)u$ and $(1-\chi_L)g$.
Taking the product of the two endpoint cutoffs and then mollifying
inside $(0,\pi)$ gives compact smooth approximation in the graph
norm of both factors. The maximal weak graph is closed; integration
by parts identifies it with the adjoint of the compact smooth
operator. The approximation identifies it also with the closure.
Thus $D_0$ is self-adjoint on its maximal weak domain. Adding
$c_0\sigma_1$ proves the domain and core assertions for $A_{s,0}$.

\subsection{The scalar levels and their first-order pairing}

The scalar sectors below are the spin-weight one and two spherical
operators, after conjugation to $L^2(\dd\theta)$ and constant shifts.
Their harmonic interpretation is classical \cite{GoldbergEtAl}; we give
the basis and the shifts explicitly for the angular realization used here.

The constant $\sigma_1$ preserves this domain and anticommutes with
$D_0$. Therefore, on the iterated domain,
\begin{equation}\label{eq:massless-square}
 A_{s,0}^2=D_0^2+c_0^2,
 \qquad D_0^2=-\partial_\theta^2+W_n^2-W_n'\sigma_1.
\end{equation}
The $\sigma_1=+1,-1$ sectors have respective expressions
\begin{align}
 \mathcal L_2&=-\partial_\theta^2
       +\frac{(n+2\cos\theta)^2-1/4}{\sin^2\theta}+\tfrac74,
                                                   \label{eq:scalar-L-two}\\
 \mathcal L_1&=-\partial_\theta^2
       +\frac{(n+\cos\theta)^2-1/4}{\sin^2\theta}-\tfrac54.
                                                   \label{eq:scalar-L-one}
\end{align}
For $j=1,2$, put $\alpha_j=|n+j|$, $\delta_j=|n-j|$, and
\begin{equation}\label{eq:Jacobi-functions}
 u_{j,N}=(\sin(\theta/2))^{\alpha_j+1/2}
         (\cos(\theta/2))^{\delta_j+1/2}
         P_N^{(\alpha_j,\delta_j)}(\cos\theta),\qquad N\ge0.
\end{equation}
The Jacobi equation gives
\[
 \mathcal L_ju_{j,N}=\Lambda_\ell u_{j,N},\qquad
 \Lambda_\ell=(\ell-1)(\ell+2),\qquad
 \ell=N+\max(|n|,j).
\]
These functions and their first-order images belong to $L^2$.
At noncritical endpoints their order is at least $t^{3/2}$ before
differentiation. At a critical endpoint they are $\sqrt t$ times a
smooth function of $t^2$; the singular factor
$\partial_t-1/(2t)+O(t)$ cancels the leading term, leaving
$O(t^{3/2})$. The partner equation then places that first image in
the opposite maximal factor domain, so these are eigenvectors of
the genuine iterated operator in \eqref{eq:massless-square}.

The substitution $x=\cos\theta$ identifies their norms with Jacobi
weighted norms:
\[
 \|u_{j,N}\|^2=2^{-\alpha_j-\delta_j-1}
   \int_{-1}^1(1-x)^{\alpha_j}(1+x)^{\delta_j}
                    |P_N^{(\alpha_j,\delta_j)}(x)|^2\,\dd x.
\]
Jacobi polynomials are orthogonal by their divergence-form equation;
their distinct degrees span all polynomials. Density of polynomials
in this finite weighted $L^2$ space proves completeness.

For a normalized positive-sector vector $F_\ell$ at $\Lambda_\ell>0$,
let $G_\ell=D_0F_\ell/\sqrt{\Lambda_\ell}$. Self-adjointness gives
\[
 D_0F_\ell=\sqrt{\Lambda_\ell}G_\ell,\qquad
 D_0G_\ell=\sqrt{\Lambda_\ell}F_\ell.
\]
The scalar levels in each sector are simple, so this pairs every
positive level. Diagonalizing \eqref{eq:paired-angular-matrix}
gives \eqref{eq:zero-spectrum}. The unpaired first-order solutions are
\[
 \begin{aligned}
 q_+f=0&:\quad f=C(\sin\theta)^{-3/2}(\tan(\theta/2))^{-n},\\
 q_-g=0&:\quad g=C(\sin\theta)^{3/2}(\tan(\theta/2))^n.
 \end{aligned}
\]
The first is never $L^2$ at both ends. The second is $L^2$ exactly
for $|n|\le1$ and has $\sigma_1=-1$, hence eigenvalue $-c_0$.

For the resulting complete orthonormal eigenbasis $(v_k)$ with real
eigenvalues $\lambda_k$, self-adjointness gives
\[
 u\in\mathcal D_s\quad\Longleftrightarrow\quad
       \sum_k\lambda_k^2|\langle v_k,u\rangle|^2<\infty.
\]
The reverse implication follows either from closedness applied to
finite spectral sums or by testing the adjoint graph. Since
$|\lambda_k|\to\infty$, the diagonal resolvent is compact, and no
additional spectral values occur. Bounded perturbation gives a
nonempty compact resolvent for $A_s(\omega)$ as well: for
$|\Impart z|>|\omega|\|B_s\|$, factor
$A_s(\omega)-z=[I+\omega B_s(A_{s,0}-z)^{-1}](A_{s,0}-z)$.

\section{The horizon inverse: the parameter inequality}\label{app:exceptional}

The proof of Lemma~\ref{lem:exceptional-inverse} reduces to
$2c_0q_H>\kappa_H(q_H^2+B_*^2)$. To verify its sign set
\[
 D_*=1-(Q/M)^2>0,\qquad
 \delta_*=\sqrt{1-(a/M)^2-(Q/M)^2}>0.
\]
Then
\[
 \frac{q_H}M=\frac{2(Q/M)(D_*+\delta_*)}{D_*},\quad
 M\kappa_H=\frac{\delta_*}{1+D_*+2\delta_*},\quad
 \frac{B_*^2}{M^2}=
       \frac{(D_*-\delta_*^2)(2-D_*)^2}{D_*^2}.
\]
Substitution gives
\begin{equation}\label{eq:exceptional-positive-polynomial}
 \frac{2c_0q_H-\kappa_H(q_H^2+B_*^2)}M
  =\frac{P(D_*,\delta_*)}{D_*(1+D_*+2\delta_*)}>0,
\end{equation}
where
\begin{align*}
 P(D_*,\delta_*)={}&3D_*^2\delta_*+6D_*^2+D_*\delta_*^3
                 +8D_*\delta_*^2\\
                  &+18D_*\delta_*+6D_*+4\delta_*^2+2\delta_*.
\end{align*}
Every coefficient is positive. This proves the strict inequality used
in the angular inverse without using radial uniqueness.

\section{Transform identities and angular graph estimates}\label{app:transform}

\subsection{Weighted distributions and Fourier identification}

For a coefficient satisfying \eqref{eq:source-class}, every moment is
integrable on a smaller half-plane: choose
$\sigma<\sigma'<\lambda$ and bound $r^ke^{\sigma r}$ by
$C_ke^{\sigma'r}$. Dominated differentiation therefore proves
holomorphy of \eqref{eq:source-transform}. The same observation justifies
all its derivatives and polynomial radial operations.

For a horizontal line $z=t+\ii\sigma$, weighting a distributional
derivative gives
\[
 e^{\sigma r}\partial_rS=(\partial_r-\sigma)(e^{\sigma r}S).
\]
Thus its Fourier multiplier is $\ii t-\sigma=\ii z$. Since the
weighted coefficients are $L^1$, their derivatives are tempered
distributions. Their Fourier transforms are exactly the continuous
functions in \eqref{eq:source-transform}. Equality of two distributional
representations on compact tests implies equality after weighting;
compact cutoff approximation of Schwartz tests then identifies their
tempered distributions. This proves representation independence and
the Fourier injectivity used in Section~\ref{sec:energy}.

For a coefficient supported in $[r_+,\infty)$ and
$\Impart z\le\sigma_*<\lambda$,
\[
 \|\widehat g(z)\|
 \le e^{r_+\Impart z}
        \int_{r_+}^\infty e^{\sigma_*(r-r_+)}\|g(r)\|\,\dd r.
\]
Distributional derivatives multiply this by powers of $z$; transform derivatives
insert moments. This proves \eqref{eq:support-transform-estimate}.

\subsection{The angular images as transforms of distributions}

Let $\tau=\ii s$ and $P=\Delta\partial_r+U_s$. Define distributions using
only radial operations:
\begin{equation}\label{eq:graph-source-formulas}
 S_v=\tau^{-1}(R_s\mathsf v-\partial_r\mathsf j),\qquad
 S_j=\tau^{-1}(P\mathsf v-R_s\mathsf j),\qquad
 S_{vv}=\tau^{-1}(R_sS_v-\partial_rS_j).
\end{equation}
The joint weak pair states exactly that $S_v,S_j$ are the weak
angular images of $\mathsf v,\mathsf j$. Taking transforms and
using the maximal-domain characterization gives
\[
 (\widehat{\mathsf v},\widehat S_v),\quad
 (\widehat{\mathsf j},\widehat S_j)\in\operatorname{graph}A_s(\omega).
\]
Both coordinates are holomorphic. Difference quotients stay in this
closed linear graph, as do their limits. Applying the radial
operations in \eqref{eq:graph-source-formulas} to these graph-valued
functions yields
$(\widehat S_v,\widehat S_{vv})\in\operatorname{graph}A_s(\omega)$.
Consequently $\widehat{\mathsf v}\in\Dom A_s(\omega)^2$.

The zero-frequency graph coordinates are
\begin{align*}
 A_{s,0}\widehat{\mathsf v}
     &=\widehat S_v-\omega B_s\widehat{\mathsf v},\\
 A_{s,0}^2\widehat{\mathsf v}
     &=\widehat S_{vv}-\omega\mathcal V_s\widehat{\mathsf v}
                                      -\omega^2B_s^2\widehat{\mathsf v}.
\end{align*}
Every expression on the right is a transform of a distribution with the
same support and threshold, because the angular multipliers used
there are bounded. This proves the square-domain lift and its
support-sensitive estimate, using only ambient weighted bounds on
the original distributions.

\subsection{The ordered radial calculation}

Expanding \eqref{eq:third-order} before transforming gives
\begin{align*}
 \mathcal P_s={}&\Delta\partial_r^3+(2\Delta'+U_s)\partial_r^2
 +(\Delta''+2U_s'-R_s^2-A_s^2)\partial_r\\
 &+U_s''-(3R_s-\ii sA_s)R_s'.
\end{align*}
In a term $r^j\partial_r^k\mathsf v$, the exact rule on the ray is
\[
 r^j\partial_r^k\mathsf v
 \longmapsto (\ii/\omega)^j\partial_x^j
                    [(\ii\omega x)^k\mathscr V].
\]
Substitute $\Delta=r^2-2Mr+a^2+Q^2$,
$R_s=-s\omega dr+s\omega cQ+\ii c_0$, and
$U_s=(1+3s)\Delta'/2-2\ii(K-c\omega\Delta)$.
Collecting derivatives and dividing by $\ii\omega$ gives
\begin{equation}\label{eq:transformed-raw}
 \mathfrak a\mathscr V''+(\mathfrak b_s+\ii\omega\mathfrak c)\mathscr V'
 +\bigl(\mathfrak D_{0,s}(A_s)+2am\omega x^2
                   -\omega^2\mathfrak D_2+\ii\omega\mathfrak e_s\bigr)
                  \mathscr V=0,
\end{equation}
where
\begin{align}
 \mathfrak a&=x(x+c)(x+c+2),&
 \mathfrak c&=2Mx(x+c)^2,\nonumber\\
 \mathfrak b_s&=x^2-c(c+2)-3sx(x+c+2),&
 \mathfrak e_s&=M(x+c)(x-c-3sx),\label{eq:Fourier-coefficients}\\
 \mathfrak D_{0,s}(A)&=(c_0^2-A^2)x+\tfrac{3s}{2}b-dA,&\nonumber\\
 \mathfrak D_2&=(a^2+Q^2)x^3 &&\nonumber\\
 &\quad+[2a^2+2c(a^2+Q^2)]x^2+Q^2c^2x. &&\nonumber
\end{align}
These are Hintz's Fourier coefficients \cite{HintzSeparation},
after scaling the Fourier variable by $\omega$.

The integrating weights are
\begin{equation}\label{eq:integrating-weights}
 \mathfrak f_s=x^{-2}(x+c)^{-3s},\qquad
 p_s=\frac{x+c+2}{x(x+c)^{3s-1}},\qquad
 q_s=\frac{M(x+c)^{2-3s}}x.
\end{equation}
They satisfy
$\mathfrak f_s\mathfrak a=p_s$,
$p_s'=\mathfrak f_s\mathfrak b_s$,
$\mathfrak f_s\mathfrak c=2q_s$, and
$q_s'=\mathfrak f_s\mathfrak e_s$.
The phase in \eqref{eq:transform-phase} satisfies $\chi'=q_s/p_s$.
Multiplication by $\mathfrak f_s$ and this phase change eliminate the
mixed first derivative. Expanding $A_s(\omega)^2$ by
\eqref{eq:square-domain} yields \eqref{eq:quadratic-strong}, with
\begin{align}
 -V_{0,s}&=\mathfrak f_s[(c_0^2-A_{s,0}^2)x+\tfrac{3s}{2}b-dA_{s,0}],
                                      \label{eq:constant-form}\\
 L_{1,s}&=\mathfrak f_s[-x\mathcal V_s-dB_s+2amx^2I],
                                      \label{eq:linear-form}\\
 C_s&=q_s^2/p_s-\mathfrak f_s\mathfrak D_2
                         -\mathfrak f_sxB_s^2.\label{eq:quadratic-form}
\end{align}
The weak angular calculation is legitimate on compact angular tests;
the graph construction above makes it a strong equation before any
energy pairing.

\section{The Maxwell normalization and CKY identities}\label{app:CKY}

\subsection{Variations of the normalized form and its divergence}

The chiral field and invariant in \eqref{eq:chiral-invariant} have variations
\begin{align}
 \dot{\mathcal F}&=f-\ii(*f+(\dot *_h)F),&
 (\dot *_h)F&=\tfrac12(\operatorname{tr}_gh)*F-*(h^\sharp\!\cdot F),
                                             \label{eq:star-variation}\\
 \dot I&=2g^{ac}g^{bd}\mathcal F_{ab}\dot{\mathcal F}_{cd}
               -2h^{ac}g^{bd}\mathcal F_{ab}\mathcal F_{cd}.
 &&\label{eq:I-variation}
\end{align}
Here $(h^\sharp\!\cdot F)_{ab}=h_a{}^cF_{cb}+h_b{}^cF_{ac}$.
Substitution into \eqref{eq:K-variation} gives the normalized two-form
variation entirely in terms of $h,f$.

Varying the raised divergence in \eqref{eq:Y-definition} gives its
coordinate expression. Put
\[
 \begin{aligned}
 v_{0j}&=\tfrac13g^{aq}\nabla_q(K_0)_{aj},\\
 C^v{}_{qa}&=\tfrac12g^{vu}(\nabla_qh_{au}+\nabla_ah_{qu}-\nabla_uh_{qa}).
 \end{aligned}
\]
Then
\begin{equation}\label{eq:explicit-Y}
 \begin{split}
 Y^b={}&-h^{bj}v_{0j}-\tfrac13g^{bj}h^{aq}\nabla_q(K_0)_{aj}\\
 &+\tfrac13g^{bj}g^{aq}
   [\nabla_q\dot K_{aj}-C^v{}_{qa}(K_0)_{vj}-C^v{}_{qj}(K_0)_{av}].
 \end{split}
\end{equation}

\subsection{Polynomial bounds for the gauge operator}\label{app:CKY-gauge-bounds}

We work with spacetime tensor components in $(t,x,y,z)$. In these
coordinates $g$ and $g^{-1}$ have smooth limits at infinity. After
extracting the indicated powers of $r$, the background fields
\begin{equation}\label{eq:gauge-background-weights}
 r^2F,\qquad r^2\mathcal F,\qquad r^{-3}B_0,\qquad
 r^{-4}I_0^{-1},\qquad r^{-1}K_0
\end{equation}
have components smooth in $r^{-1}$ and the angular direction up to
$r^{-1}=0$. For $B_0$ and $I_0^{-1}$ this follows directly from
\eqref{eq:chiral-background}, since $z_0/r=1-\ii a\cos\theta/r$.
For the two-forms it follows from \eqref{eq:maxwell-background}, the
smooth Hodge star determined by $g$, and $K_0=B_0\mathcal F$.
Thus these factors and their finitely many Cartesian derivatives have
polynomial bounds, uniformly on a finite regular angular cover.

Equations \eqref{eq:star-variation}--\eqref{eq:I-variation} express
$\dot K$ as an algebraic linear function of $h,f$, with background
coefficients having polynomial bounds through two derivatives.
Substituting in \eqref{eq:explicit-Y} and replacing time derivatives
by $\mu$ gives
\begin{equation}\label{eq:gauge-operator-coefficients}
 X^a=\sum_{|\alpha|\le1}
       \left(\mathsf P_\alpha^{a,bc}\partial_{x,y,z}^\alpha h_{bc}
             +\mathsf Q_\alpha^{a,bc}\partial_{x,y,z}^\alpha f_{bc}\right).
\end{equation}
The coefficient arrays, including the fixed factor $-\mu^{-1}$, satisfy
\begin{equation}\label{eq:gauge-coefficient-bounds}
 |\mathsf P_\alpha|+|\partial_{x,y,z}\mathsf P_\alpha|
 +|\mathsf Q_\alpha|+|\partial_{x,y,z}\mathsf Q_\alpha|
       \le C(1+r)^N,\qquad |\alpha|\le1.
\end{equation}
Differentiating \eqref{eq:gauge-operator-coefficients} once and using
\eqref{eq:gauge-coefficient-bounds} proves
\eqref{eq:gauge-vector-jet-bound}.

\subsection{The aligned Maxwell calculation}

In the source-normalized frame take
$e_0=e_{00'}$, $e_1=e_{11'}$, $e_2=e_{01'}$, $e_3=e_{10'}$,
with $\epsilon_{01}=1$ in both spin factors. A two-form has encoding
\[
 F_{AA'BB'}=\phi_{AB}\epsilon_{A'B'}
                         +\widetilde\phi_{A'B'}\epsilon_{AB}.
\]
The phantom adjustment aligns both factors through first order:
$\phi=\left(\begin{smallmatrix}0&\varphi\\\varphi&0\end{smallmatrix}\right)$,
$\widetilde\phi=\left(\begin{smallmatrix}0&\widetilde \varphi\\
\widetilde \varphi&0\end{smallmatrix}\right)$. The factors are independent
for complex perturbations. Write the unprimed connection in direction
$e_q$ as $\left(\begin{smallmatrix}\mathfrak a_q&\mathfrak b_q\\
\mathfrak c_q&-\mathfrak a_q\end{smallmatrix}\right)$.
Let $J_j=\nabla^iF_{ij}$ and
$\mathscr B_{ijk}=\nabla_iF_{jk}+\nabla_jF_{ki}+\nabla_kF_{ij}$.
Expanding the tensor-product connection gives
\begin{equation}\label{eq:Maxwell-contractions}
 \begin{pmatrix}
 D_0\varphi+2\varphi\mathfrak c_3\\D_1\varphi+2\varphi\mathfrak b_2\\
 D_2\varphi+2\varphi\mathfrak c_1\\D_3\varphi+2\varphi\mathfrak b_0
 \end{pmatrix}
 =\frac12\begin{pmatrix}
 -J_0-\mathscr B_{023}\\J_1-\mathscr B_{123}\\
 -J_2+\mathscr B_{012}\\J_3+\mathscr B_{013}
 \end{pmatrix}.
\end{equation}
The terms from the primed connection and $\widetilde \varphi$ cancel in
these four combinations. The tensor Maxwell equations give the
transport equations \eqref{eq:Maxwell-middle-transport}.

The chiral form has spinor $2\phi_{AB}$, hence $I=-16\varphi^2$.
For a local logarithm $L$ with $e^L=I$ and the constant normalization
implicit in \eqref{eq:normalized-K}, its middle component has form
$k_K=2C_*e^{-3L/4}\varphi$. Since $\varphi D_qL=2D_q\varphi$,
\[
 D_qk_K=-\tfrac12(k_K/\varphi)D_q\varphi=k_K\mathfrak v_q.
\]
For $\kappa_{AB}=\left(\begin{smallmatrix}0&k_K\\k_K&0\end{smallmatrix}\right)$,
the four columns $ABC=000,001,011,111$ of
$S_{A'ABC}=\nabla_{A'(A}\kappa_{BC)}$ are
\[
\begin{array}{c|cccc}
 A'&000&001&011&111\\\hline
 0'&-2k_K\mathfrak c_0&\frac23(D_0k_K-k_K\mathfrak c_3)
       &\frac23(D_3k_K-k_K\mathfrak b_0)&-2k_K\mathfrak b_3\\
 1'&-2k_K\mathfrak c_2&\frac23(D_2k_K-k_K\mathfrak c_1)
       &\frac23(D_1k_K-k_K\mathfrak b_2)&-2k_K\mathfrak b_1
\end{array}
\]
The four extreme coefficients vanish by the two radiative tuples;
the other entries vanish by transport. The tensor defect is
\[
 \mathscr D_{AA'BB'CC'}
   =\epsilon_{B'C'}S_{A'ABC}+\epsilon_{A'C'}S_{B'BAC},
\]
which proves \eqref{eq:CKY-defect} including its trace convention.
These are identities of the first variations on each open patch;
spatial differentiation therefore gives the first variation of the
coordinate defect as well.

\subsection{The Ricci term and the divergence identity}

In source signature the stress factorizes as
$S_{AA'BB'}=-2\phi_{AB}\widetilde\phi_{A'B'}$, and
$\Ric^{\rm EM}=4\phi\widetilde\phi$. For a symmetric two-spinor
$P$, $P\epsilon^{-1}P^{\mathsf t}$ is antisymmetric. This proves
\[
 (\Ric^{\rm EM})_a{}^cK_{bc}
                +(\Ric^{\rm EM})_b{}^cK_{ac}=0
\]
for a Maxwell-aligned $K$. The difference between the actual Ricci
tensor and this expression is the Einstein residual, zero through
first order. This proves \eqref{eq:Ricci-alignment} with all metric
variations included.

For an arbitrary two-form $K$, use the convention
$[\nabla_d,\nabla_a]V^e=R^e{}_{fda}V^f$. Then
\[
 [\nabla_d,\nabla_a]K_{bc}
   =-R^e{}_{bda}K_{ec}-R^e{}_{cda}K_{be}.
\]
Put $J_{ab}=\nabla_av_b$ and
$C_{ab}=g^{cd}[\nabla_d,\nabla_a]K_{bc}$.
Contracting the derivative of \eqref{eq:CKY-defect} gives
\[
 2(J_{ab}+J_{ba})=C_{ab}+C_{ba}
                   -2g_{ab}\operatorname{tr}_gJ-\mathscr Q_{ab}.
\]
The curvature symmetries and alternation of $K$ give
$C_{ab}+C_{ba}=\mathscr O_{ab}$, whose trace vanishes.
Taking the trace yields
$12\operatorname{tr}_gJ=-\operatorname{tr}_g\mathscr Q$.
Substitution proves \eqref{eq:divergence-defect-identity}.

\subsection{The background divergence and complex variations}

The components of $H_{\rm pr}$ needed for the divergence are
\[
 H_{\rm pr}^{rt}=\frac{r(r^2+a^2)}\Sigma,\quad
 H_{\rm pr}^{\theta t}=\frac{a^2\sin\theta\cos\theta}\Sigma,\quad
 H_{\rm pr}^{r\phi}=\frac{ar}\Sigma,\quad
 H_{\rm pr}^{\theta\phi}=\frac{a\cot\theta}\Sigma.
\]
For an alternating tensor,
$\nabla_aH^{ab}=(\Sigma\sin\theta)^{-1}
\partial_a(\Sigma\sin\theta H^{ab})$. Its $t$ numerator is
\[
 \sin\theta(3r^2+a^2)+a^2\partial_\theta(\sin^2\theta\cos\theta)
       =3\Sigma\sin\theta,
\]
and the $\phi$ numerator is $a\sin\theta-a\sin\theta=0$.
The other components vanish by stationarity and axisymmetry.
Closedness of $H_{\rm pr}$ completes
\eqref{eq:normalized-divergence}.

All first-variation formulas can be obtained from real affine
families and extended complex linearly. Equivalently, on each
neighborhood take $G_\varepsilon=g+\varepsilon h$ with its ordinary
complex matrix inverse, and
$\mathcal F_\varepsilon^{\rm eff}=\mathcal F+\varepsilon\dot{\mathcal F}$.
Contract these to form $I_\varepsilon^{\rm eff}$ and use the relative
logarithm in \eqref{eq:normalized-K}. This smooth effective family
has the required first variation, and realizes the same coordinate
connection and defect calculations. The source-signature change
$G\mapsto-G$ leaves the connection and two-form Hodge star unchanged;
the two inverse metrics in the raised divergence cancel its signs.
Thus the vector $Y$ and \eqref{eq:metric-gauge-recovery} have the
physical signature used in the main theorem.

\subsection*{Acknowledgements}

We thank Xiaoning Wu and Hongwei Tan for helpful discussions.
We are particularly grateful to Xiaoning Wu for his careful reading of the manuscript.

\subsection*{Use of Generative AI}

The authors used OpenAI Codex to assist with deriving and checking
parts of the mathematical argument, preparing the symbolic verification
scripts, and drafting and revising the manuscript. The authors are
responsible for the proofs and the final text.

\subsection*{Statements and Declarations}

\noindent\textbf{Funding.} No specific funding was received for this research.

\noindent\textbf{Data Availability.} This study used no empirical datasets.

\begingroup
\interlinepenalty=10000 
\setlength{\bibsep}{0pt}
\renewcommand{\bibnumfmt}[1]{#1.}

\endgroup
\end{document}